\documentclass{article}
\usepackage{iclr2027_conference,times}
\usepackage{amsmath,amsfonts}

\usepackage{hyperref}
\usepackage{xcolor} 
\hypersetup{
  colorlinks=true, 
  linkcolor=[rgb]{0.0,0.2,0.6}, 
  citecolor=[rgb]{0.0,0.2,0.6}, 
  urlcolor=[rgb]{0.0,0.2,0.6}}

\usepackage{url}
\usepackage{booktabs}
\usepackage{enumitem}
\usepackage{xspace}
\usepackage{graphicx}
\usepackage{subcaption}

\newcommand{\Name}{\mbox{SynQBench}\xspace}

\usepackage{tabularx}
\usepackage{array}
\usepackage{float}

\usepackage{xurl}
\usepackage{placeins}

\newcolumntype{Y}{>{\raggedright\arraybackslash}X}

\title{SynQBench: Hardware-Grounded Synthetic \\ Benchmarks for Neural Quantum Error \\ Correction Decoders}

\author{Adrian Liu$^{\dagger}$\thanks{Equal contribution.},
Yifei Cui$^{\dagger}$\footnotemark[1], Boyu Jin$^{\dagger}$,
Wan-Hsuan Lin$^{\ddagger}$, Hanyu Wang$^{\dagger}$, Jason Cong$^{\dagger}$ \\
\small $^{\dagger}$University of California, Los Angeles
\quad $^{\ddagger}$QuEra Computing Inc. \\
\small
\{\href{mailto:adrianliu@ucla.edu}{adrianliu},
\href{mailto:cui03@ucla.edu}{cui03},
\href{mailto:zenojin@ucla.edu}{zenojin}\}@ucla.edu,
\href{mailto:wlin@quera.com}{wlin@quera.com},
\href{mailto:hanyuwang@ucla.edu}{hanyuwang@ucla.edu},
\href{mailto:cong@cs.ucla.edu}{cong@cs.ucla.edu}
}

\iclrfinalcopy
\begin{document}

\raggedbottom

\maketitle
\pagestyle{plain}

\vspace{-11pt}
\begin{abstract}
\vspace{-4pt}
Neural decoders for quantum error correction (QEC) rely heavily on synthetic data for both training and evaluation. However, the field currently lacks standardized, hardware-grounded benchmarks. Consequently, existing studies commonly depend on custom datasets with simplified noise assumptions, compromising the data quality and limiting the hardware relevance of resulting conclusions. In this work, we introduce \Name, a hardware-grounded synthetic benchmark for neural QEC decoders. \Name integrates device-dependent physical profiles and empirical calibrations into a circuit-aware noise model, enabling the scalable generation of faithful, labeled syndrome data. We validate the statistical fidelity of \Name against Google's Willow processor measurements, achieving an $8.2\times$ reduction in the mean absolute error of detector-event rates relative to the widely used SI1000 model, alongside closer agreement with hardware spatial and temporal correlations that persists even after enhancing baselines with calibration. 
Furthermore, we demonstrate dual downstream value of \Name across the decoder development lifecycle: training on \Name reduces hardware logical error rates by $30.6$ to $52.5\%$ relative to conventional baselines, and by $12.6$ to $18.7\%$ relative to their calibrated versions, across four decoder architectures, while evaluating on \Name narrows the sim-to-real gap in logical error rate by more than $16\times$ across 24 trained decoders and ranks them nearly as the hardware does. Together, these results position \Name as a standardized, hardware-grounded foundation for reproducible neural QEC decoder development and assessment.
\end{abstract}

\section{Introduction} \label{sec:intro}
Quantum error correction (QEC) forms the foundation of fault-tolerant quantum computing (FTQC) by protecting logical information from physical noise~\citep{Gottesman1998, Terhal2015QEC}. By encoding logical information across multiple physical qubits and repeatedly measuring stabilizer checks, QEC detects errors without directly measuring the encoded quantum state. Recent demonstrations of logical error suppression on superconducting processors underscore its growing practical importance~\citep{GoogleQuantumAI2023Sycamore,GoogleQuantumAI2025Willow}. Realizing this protection requires classical decoders to interpret noisy syndrome histories and infer a recovery that preserves the logical information~\citep{Dennis2002}, making decoding accuracy central to the reliability of logical computation.

Within this landscape, neural decoders have emerged as a highly promising approach. By learning error correlations directly from data, these models flexibly capture complex, high-order noise patterns that conventional decoding approximations struggle to resolve, yielding substantial accuracy gains~\citep{Bausch2024, Hu2025GraphQEC, Gu2026Cascade}. Consequently, the effectiveness of neural decoders relies heavily on the statistical fidelity and diversity of the data used in their development. Because experimental datasets currently remain constrained in volume and coverage across code configurations, synthetic noise data becomes indispensable for both model training and systematic evaluation~\citep{GoogleQuantumAI2023Sycamore, Bausch2024}. This reliance endows synthetic data with two distinct but deeply interconnected roles: it dictates the physical error distributions and correlations exposed to the model during training, while also defining the conditions to assess decoder performance during evaluation.

\begin{figure}[t]
\centering
\includegraphics[width=\linewidth]{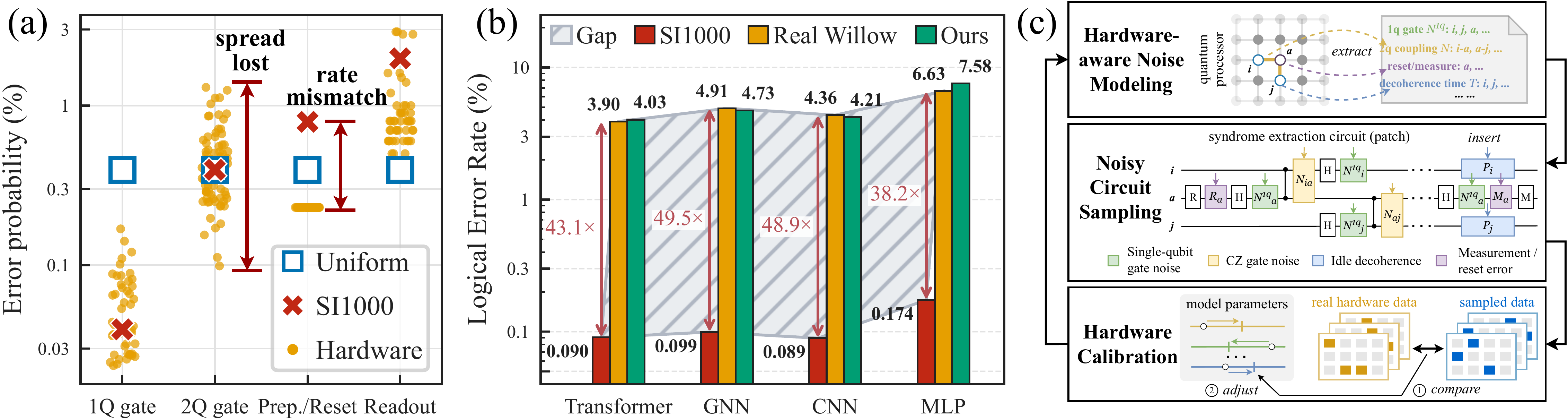}
\caption{Motivation and our solution.
\textbf{(a)} Simplified noise models misrepresent hardware error rates and local variability.
\textbf{(b)} LERs of decoders trained on SI1000 ($p=0.001$), evaluated on SI1000, held-out Willow shots, and \Name (log scale): SI1000 underestimates the hardware LER by $38$--$50\times$, whereas \Name tracks it.
\textbf{(c)} Overview of the \Name pipeline.}
\label{fig:intro-overview}
\end{figure}

Despite this foundational role of synthetic data, the development of shared, hardware-grounded benchmarks has lagged significantly behind the rapid pace of architectural innovation in neural decoders~\citep{Maurya2025DecoderBench}.
Current literature therefore commonly evaluates models under custom synthetic regimes operating on simplified noise assumptions~\citep{Meinerz2022Scalable}, including the widely used SI1000 model~\citep{Gidney2021Honeycomb}.
By enforcing uniform rates or fixed operational ratios, these models overlook local hardware variability and misrepresent operation-specific error probabilities (Figure~\ref{fig:intro-overview}(a)), compromising training data quality by omitting realistic error diversity. Fitting their global error rate to hardware data matches the overall noise scale but not this structure (Section~\ref{sec:fidelity}).
This discrepancy can also produce a substantial sim-to-real gap during evaluation, with decoders exhibiting much higher logical error rates on experimental data than on idealistic synthetic benchmarks (Figure~\ref{fig:intro-overview}(b)), diminishing the real-world validity of resulting conclusions.
These limitations underscore a pressing need for a standardized benchmark grounded in empirical hardware evidence to enable realistic decoder training, rigorous evaluation, and direct cross-study comparison.

In this work, we introduce \textbf{\Name}, a hardware-grounded synthetic benchmark for neural QEC decoders. 
By combining hardware-aware noise modeling, noisy circuit sampling, and calibration against experimental syndrome statistics, \Name systematically generates labeled syndrome data that capture spatial noise heterogeneity and the temporal structure of syndrome-extraction circuits (Figure~\ref{fig:intro-overview}(c)).
We validate \Name by demonstrating its statistical fidelity to physical hardware alongside its practical utility in downstream neural decoder training and evaluation. Together, these studies establish a rigorous empirical foundation for leveraging \Name in neural decoder development and assessment. Particularly, this paper makes the following contributions:
\begin{itemize}[leftmargin=*]
\item \textbf{Systematic Hardware-Grounded Data Generation.} We present a unified generation pipeline that integrates a circuit-aware noise model calibrated against experimental syndrome statistics. This workflow generates standardized, labeled datasets, establishing a common foundation for reproducible neural QEC decoder training and benchmarking.
\item \textbf{Experimentally Validated Noise Fidelity.} We validate \Name against Willow hardware measurements, demonstrating that it reduces detector-event-rate mean absolute error by $8.2\times$ over SI1000 and remains at least $2.2\times$ lower even when the global noise rate of SI1000 and Uniform is fitted to the same hardware data. Relative to these calibrated baselines, it also lowers spatial and temporal correlation residuals by $3.1\times$ and $5.1\times$, yielding improved fidelity to both local noise heterogeneity and hardware syndrome dependencies.
\item \textbf{Downstream Value in Training and Evaluation.} We demonstrate that \Name provides dual benefits for neural decoding. Training decoders on \Name reduces Willow logical error rates by $30.6$ to $52.5\%$ relative to SI1000 and Uniform, and by $12.6$ to $18.7\%$ relative to their calibrated versions, with the gains confirmed at the level of individual shots. Evaluation on \Name narrows the mean sim-to-real gap by $16.5\times$ relative to SI1000 and ranks decoders nearly as the hardware does (Spearman $\rho=0.97$, versus at most $0.69$ for SI1000 and Uniform, calibrated or not), yielding performance estimates that closely mirror physical device behavior.
\end{itemize}

\section{Background} \label{sec:background}
\subsection{Quantum Error Correction Decoding}

An $[[n,k,d]]$ stabilizer code embeds $k$ logical qubits into $n$ physical qubits, where code distance $d$ is the minimum weight of an undetectable logical Pauli operator~\citep{Gottesman1997}. Commuting parity checks, called stabilizers, extract error syndromes without directly measuring and collapsing the encoded logical state~\citep{Riste2015}. For example, a surface code of distance $d$ has parameters $[[d^2,1,d]]$, encoding one logical qubit into $d^2$ physical data qubits.

A quantum memory experiment initializes a logical state, executes repeated stabilizer measurement rounds, and terminates with a data-qubit readout. The resulting detection-event history is a binary vector $\mathbf{s}\in\{0,1\}^{D}$, where $D$ is the number of detector events and each entry indicates a parity change between consecutive rounds or a boundary event relative to the noiseless expectations. Each execution, or shot, is paired with a target $\mathbf{y}\in\{0,1\}^{k}$ whose entries record flips of the $k$ measured logical observables.

A decoder predicts the corresponding logical correction $\hat{\mathbf{y}}=f(\mathbf{s})$. We count a shot as a logical failure if the prediction disagrees with the target in at least one logical observable. Over $N$ evaluation shots, the shot-level logical error rate (LER) is therefore defined as
\begin{equation}
\widehat{\mathrm{LER}}(f)
=
\frac{1}{N}
\sum_{i=1}^{N}
\mathbf{1}\!\left[f(\mathbf{s}_i)\neq\mathbf{y}_i\right].
\label{eq:logical-error-rate}
\end{equation}

\subsection{Noise Modeling and Benchmark Data}

Noise modeling provides a circuit-level description of physical errors during QEC by specifying how errors occur during gates, initialization, measurement, and idle operations~\citep{Gidney2021Honeycomb}. Neural decoder studies often adopt simplified parameterizations in which these error processes are governed by a single physical error rate, either uniformly or through fixed ratios across operation types~\citep{Varsamopoulos2020Comparing, Bausch2024}. SI1000, for example, assigns operation-dependent error rates inspired by superconducting hardware~\citep{Gidney2021Honeycomb}. While such models offer controlled environments for decoder development, their stylized assumptions fail to reproduce the statistics of a particular device, creating potential discrepancies between simulated and experimental noise distributions~\citep{Manor2026SimToReal}. These circuit-level models can be sampled efficiently with tools such as Stim to generate the large syndrome datasets required for neural decoder training and evaluation~\citep{Gidney2021Stim}.

Experimental data from superconducting processors such as Sycamore and Willow provide direct evidence of hardware noise, but their limited volume makes them insufficient as the sole source of large-scale training data~\citep{GoogleQuantumAI2023Sycamore,GoogleQuantumAI2025Willow}. Prior work therefore combines synthetic data with experimental observations, either through hardware-informed simulation or fine-tuning on device data~\citep{Bausch2024,Yan2026Rethink}. These developments motivate extending the use of experimental data beyond individual decoder studies: calibrating a reusable circuit-level noise model from finite hardware observations enables the generation of substantially larger synthetic datasets, which provide a common, hardware-grounded distribution for neural decoder training and evaluation.

\section{\Name: Construction and Benchmark Protocol} \label{sec:noise}
\subsection{Hardware-Aware Circuit-Level Noise Model}
\label{sec:circuit-aware-noise}

Generating realistic synthetic syndrome data requires modeling noise at each
circuit location rather than matching only an average physical error rate.
Hardware errors differ across qubits and couplers, and the noise at each
circuit location depends on the operation and its duration.
Homogeneous circuit-level models replace these differences with one or a
few global parameters, losing device-specific patterns that affect detector
statistics. Following the PAEMS framework~\citep{he2026paems}, we construct the noise
channel for each scheduled circuit location from the hardware profile of a
real quantum processor. While PAEMS fits a qubit-resolved model to repetition codes and evaluates only noise statistics, \Name{} adapts this construction to surface-code circuits, calibrates it to hardware syndrome statistics (Section~\ref{sec:calibration}), and establishes a benchmark for neural decoders.
The channel depends on the operation, the qubits or coupler involved, the
operation duration, and the corresponding hardware parameters. Together,
these fine-grained noise channels form our hardware-aware circuit-level
noise model, which captures spatial variation and schedule-dependent noise.

To parameterize these location-specific channels, we use three groups of
hardware information. Qubit-level parameters include coherence times,
single-qubit gate errors and durations, and readout durations. Coupler-level
parameters describe the error rates and durations of two-qubit gates on each
physical connection. The hardware profile also provides state-preparation,
measurement, and reset error probabilities for each physical qubit. Together
with the scheduled circuit, these parameters determine the noise assigned to
each gate, idle, measurement, and reset location. Complete parameter
definitions are provided in Appendix~\ref{app:HW Profiles}.

At each circuit location, we convert the relevant hardware parameters into a
stochastic Pauli channel. For gate and idle locations, the coherence times and
operation duration define a duration-dependent Pauli channel
$\mathcal{P}_{\ell}(\tau_{\ell})$. At a gate location, we combine this channel
with the ideal operation $\mathcal{U}_{\ell}$ and a residual depolarizing
channel $\mathcal{D}_{\ell}(r_{\ell})$:
\begin{equation}
    \mathcal{E}_{\ell}
    =
    \mathcal{D}_{\ell}(r_{\ell})
    \circ
    \mathcal{P}_{\ell}(\tau_{\ell})
    \circ
    \mathcal{U}_{\ell}.
\end{equation}
The residual error is chosen so that the combined channel matches the
gate fidelity reported in the hardware profile without counting coherence
loss twice. Preparation, measurement, and reset errors are applied as Pauli
flips with their qubit-specific error probabilities. The complete channel
definitions are provided in Appendix~\ref{app:pauli-channel-construction}.

The hardware profile therefore provides a physically grounded, device-informed
initialization of the noise model, which we denote by
\textbf{\Name{}-base}. To account for differences between profile-based
predictions and observed device behavior, we next refine a selected subset of
noise parameters using hardware syndrome statistics.

\subsection{Statistics-Guided Noise-Parameter Calibration}
\label{sec:calibration}

The \Name{}-base model provides a physically grounded description of device
noise. However, device conditions evolve over time, and the influence of
hardware effects such as leakage and crosstalk can depend on the operating
context. We therefore calibrate a small subset of noise parameters using
hardware syndrome statistics, while keeping the model structure and all other
hardware parameters fixed. We denote the resulting calibrated model by
\textbf{\Name{}}. Calibration involves three components: the target statistics,  the calibrated parameter groups, and the update rule.

\textbf{The target statistics.} To compare synthetic and hardware syndrome
behavior, we use four complementary
families of detector statistics computed over the bulk rounds. These include
the detector-event rate $r_s$ of each stabilizer, the temporal correlation
$\tau_s$ of the same stabilizer across consecutive rounds, the spatial
correlation $\sigma_{ab}$ between neighboring stabilizers in the same round,
and the directed spacetime correlation $\kappa_{a\to b}$ between neighboring
stabilizers in consecutive rounds. We normalize each synthetic--hardware
difference by its estimated hardware uncertainty and form two robust
objectives: a cross-stabilizer objective over $(\sigma,\kappa)$ and a
single-stabilizer objective over $(\tau,r)$. Complete definitions of the
statistics and objectives are provided in
Appendix~\ref{app:calibration-statistics}.

\textbf{The calibrated parameter groups.}
We calibrate three groups of noise parameters according to which target
statistics they primarily affect:
\begin{equation}
    \theta_{\mathrm{CZ}}\!\rightarrow\!(\sigma,\kappa),\qquad
    \theta_{\mathrm{D}}\!\rightarrow\!\sigma,\qquad
    \theta_{\mathrm{T}}\!\rightarrow\!(\tau,r).
\end{equation}
Here, $\theta_{\mathrm{CZ}}$, $\theta_{\mathrm{D}}$, and
$\theta_{\mathrm{T}}$ scale selected CZ-gate, data-idle, and ancilla
measurement and reset error parameters, respectively.
The spacetime statistic $\kappa$ distinguishes CZ-gate effects from
data-idle effects, while $(\tau,r)$ constrains measurement and reset errors.
Further details are provided in
Appendix~\ref{app:calibrated-parameter-groups}.

\textbf{The update rule.}
Guided by these statistical roles, we calibrate the parameter groups in
alternating cross-stabilizer and single-stabilizer blocks. Within each block,
we rescale only a subset of parameters with the largest estimated effects on
the current objective. This keeps the local optimization low-dimensional and
focuses the simulation budget on the dominant synthetic--hardware mismatch.
Cross-stabilizer blocks update
$\theta_{\mathrm{CZ}}$ and $\theta_{\mathrm{D}}$ against the
$(\sigma,\kappa)$ objective, while single-stabilizer blocks update
$\theta_{\mathrm{T}}$ against the $(\tau,r)$ objective. The procedure
repeatedly performs a sequence of cross-stabilizer blocks
followed by a single-stabilizer block. Each block uses a robust Gauss--Newton
step on the calibration split to propose a parameter update. To control
overfitting, we reevaluate each proposal on a disjoint acceptance split and
retain it only if the improvement persists. Complete optimization and
acceptance rules are provided in Appendix~\ref{app:calibration-update}.

\subsection{Dataset Generation Workflow}
\label{sec:dataset-generation}

After calibration, \Name{} integrates the calibrated hardware-aware noise
model into a scheduled quantum error-correction circuit represented in
Stim~\citep{Gidney2021Stim}.
At each gate, idle, measurement, and reset location, we insert the
corresponding location-specific Pauli channel to construct a noisy circuit. We
then use Stim to sample this circuit efficiently, recording the detector events
and logical-observable outcome of each shot. The collected samples form a
reproducible benchmark for training and evaluating different decoders under
the same circuit and noise conditions.

\section{Statistical Fidelity to Hardware} \label{sec:fidelity}
\subsection{Data and Evaluation Metrics}
\label{sec:data-and-evaluation-metrics}

In this section, we evaluate how closely the synthetic syndrome data reproduce
the statistical behavior observed on hardware. Our analysis proceeds at three
progressively more comprehensive levels. At Level I, we examine detector-event
rates to assess first-order agreement in the overall error scale and
location-dependent heterogeneity. At Level II, we evaluate spatial, temporal,
and directed spacetime correlations to determine whether the synthetic data
capture structured second-order dependencies between detector events. At
Level III, we extend the evaluation beyond these structured statistics to
assess agreement with hardware across the full detector correlation matrix.

We evaluate six synthetic models: two homogeneous baselines and our hardware-aware model, each before and after hardware calibration. 
Uniform-base and SI1000-base follow Google's Willow SI1000 operating point ($p=0.001$), whereas Uniform-cal and SI1000-cal fit their global $p$ to hardware detector-event rates, yielding $p=0.00257$ and $p=0.0025$, respectively. 
Similarly, \Name{}-base and \Name{} denote our hardware-aware model before and after the statistics-guided calibration in Section~\ref{sec:calibration}. This design isolates the effects of calibration and hardware awareness: comparing each uncalibrated model with its calibrated counterpart quantifies calibration, while comparing \Name{} with Uniform-cal and SI1000-cal isolates hardware awareness.

For the hardware reference, we use the publicly released Willow dataset~\citep{GoogleQuantumAI2024Dataset}, focusing on the distance-5, 10-round, $Z$-basis surface-code memory experiment. We partition its $50{,}000$ shots into $30{,}000$ calibration, $10{,}000$ acceptance, and $10{,}000$ held-out test shots. All calibrations use only the first two splits, and all hardware comparisons in this section and in Section~\ref{sec:downstream} use the held-out shots, which this section compares with as many simulated shots per synthetic model. The complete data-partition and evaluation protocol is provided in Appendix~\ref{app:evaluation-metrics}.

\subsection{Multi-Level Statistical Agreement}

\noindent\textbf{Level I: Detector-event rate scale and heterogeneity.}
Detector-event rates (DERs) provide the first level of validation because they
measure how often errors become visible at each circuit location. We assess
absolute agreement using the mean absolute error (MAE) and pattern agreement
using the Pearson correlation coefficient $r$ across stabilizer--round cells;
precise definitions are provided in
Appendix~\ref{app:der-evaluation-metrics}. Figure~\ref{fig:detector-event-rates}
examines these properties from the stabilizer-level profile to the full set of
round-resolved rates.

\begin{figure}[htbp]
    \centering
    \includegraphics[width=\linewidth]{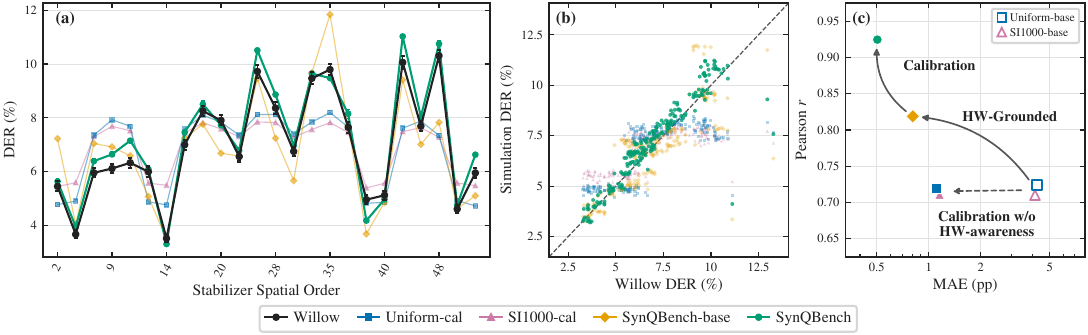}
    \caption{Detector-event rate agreement with Willow.
    \textbf{(a)} Bulk-round DER of each stabilizer, ordered by physical location.
    \textbf{(b)} Synthetic versus Willow DER for each stabilizer and round; the
    diagonal denotes perfect agreement. \textbf{(c)} MAE and Pearson $r$ of all
    six models, including Uniform-base and SI1000-base, which (a) and (b) omit for clarity;
    lower MAE and higher $r$ indicate better agreement, and HW abbreviates hardware.}
    \label{fig:detector-event-rates}
\end{figure}

Figure~\ref{fig:detector-event-rates}(a) shows that fitting $p$ raises the DERs of Uniform-cal and SI1000-cal to the hardware scale, but their profiles remain nearly flat and miss the marked peaks and valleys across stabilizers. \Name{}-base already tracks most of this profile, showing that location-specific device parameters recover much of the heterogeneity, and \Name{} follows it closely. Panels~(b) and~(c) quantify the agreement over individual stabilizer--round cells. Calibrating the homogeneous baselines reduces their MAE from $4.1$--$4.2$ to $1.1$--$1.2$~pp but leaves their Pearson $r$ at $0.71$--$0.72$, because a global rescaling preserves the relative DER pattern. In contrast, hardware-aware parameters raise $r$ to $0.82$ for \Name{}-base, and calibration raises it further to $0.92$ for \Name{} while lowering the MAE to $0.50$~pp. This MAE is $8.2\times$ lower than that of SI1000-base and $2.2$--$2.3\times$ lower than those of the calibrated baselines, even though their $p$ is fitted specifically to minimize this error.

\noindent\textbf{Level II: Structured correlation agreement.}
We evaluate the spatial, temporal, and directed spacetime correlation families defined in Section~\ref{sec:calibration} using the mean absolute residual (MAR) between synthetic and hardware features, specified in Appendix~\ref{app:correlation-evaluation-metrics}. Table~\ref{tab:structured-correlations} reports the MARs of all six models, together with the gain from calibrating \Name{} and the gain from hardware awareness relative to the better calibrated baseline.

\begin{table}[htbp]
    \centering
    \fontsize{8}{10}\selectfont
    \caption{MARs ($\times10^{-3}$, mean $\pm$ 95\% interval over five simulation seeds) between synthetic and Willow correlation features; lower is better. Calib.\ gain compares \Name{}-base with \Name{}; HW gain compares the better calibrated baseline with \Name{}.}
    \label{tab:structured-correlations}
    \setlength{\tabcolsep}{2.4pt}
    \renewcommand{\arraystretch}{1.3}
    \setlength{\aboverulesep}{0pt}
    \setlength{\belowrulesep}{0pt}
    \setlength{\extrarowheight}{1pt}
    \begin{tabular}{lcccccc!{\vrule width 0.25pt}cc}
        \toprule
        \rule[-1.2ex]{0pt}{3.2ex}& Uniform-base & SI1000-base & Uniform-cal & SI1000-cal & \Name{}-base & \textbf{\Name{}} & Calib.\ gain & HW gain \\
        \midrule
        \rule{0pt}{3ex}Spatial & 11.00\,{\scriptsize$\pm$\,0.05} & 11.55\,{\scriptsize$\pm$\,0.03} & 4.98\,{\scriptsize$\pm$\,0.07} & 6.41\,{\scriptsize$\pm$\,0.09} & 5.08\,{\scriptsize$\pm$\,0.05} & \textbf{1.60\,{\scriptsize$\pm$\,0.06}} & 3.18$\times$ & 3.12$\times$ \\
        Temporal & 7.56\,{\scriptsize$\pm$\,0.04} & 4.29\,{\scriptsize$\pm$\,0.04} & 3.95\,{\scriptsize$\pm$\,0.09} & 9.78\,{\scriptsize$\pm$\,0.06} & 5.55\,{\scriptsize$\pm$\,0.07} & \textbf{0.78\,{\scriptsize$\pm$\,0.13}} & 7.11$\times$ & 5.06$\times$ \\
        \rule[-1.2ex]{0pt}{0pt}Spacetime & 1.93\,{\scriptsize$\pm$\,0.01} & 2.51\,{\scriptsize$\pm$\,0.01} & 1.58\,{\scriptsize$\pm$\,0.04} & 1.54\,{\scriptsize$\pm$\,0.03} & 1.22\,{\scriptsize$\pm$\,0.05} & \textbf{1.07\,{\scriptsize$\pm$\,0.04}} & 1.14$\times$ & 1.44$\times$ \\
        \bottomrule
    \end{tabular}
\end{table}

\Name{} attains the lowest MAR in every correlation family, with spatial, temporal, and spacetime MARs $3.1\times$, $5.1\times$, and $1.4\times$ below those of the better calibrated baseline. Calibrating the homogeneous baselines roughly halves their spatial MAR because it matches the overall error scale, yet their residuals remain well above those of \Name{}. For SI1000-cal, calibration even raises the temporal MAR from $4.29$ to $9.78\times10^{-3}$, since scaling every channel by one factor also inflates the measurement and reset errors that govern temporal correlations.

Because the homogeneous baselines share the scheduled circuit, they retain some circuit-induced structure but not its location-dependent strength. Assigning measured parameters to individual qubits, couplers, and operations recovers much of this structure before any calibration, so that \Name{}-base already matches the calibrated baselines in spatial MAR and improves on them in spacetime MAR. Statistics-guided calibration then reduces the spatial and temporal MARs by a further $3.2\times$ and $7.1\times$, and the spacetime MAR by $1.1\times$. We next test whether these family-level improvements extend to the broader detector correlation matrix.

\noindent\textbf{Level III: Matrix-level correlation agreement.}
We extend the comparison from structured correlation families to
individual detector pairs. We apply round-window averaging
to the detector correlation matrix. This window-averaged representation
preserves the stabilizer and within-window round structure while providing a
higher-dimensional consistency check. The windowing procedure, finite-shot
masking, and matrix-level comparison metrics are detailed in
Appendix~\ref{app:full-matrix-evaluation}.

\begin{figure}[htbp]
    \centering
    \includegraphics[width=0.95\linewidth]{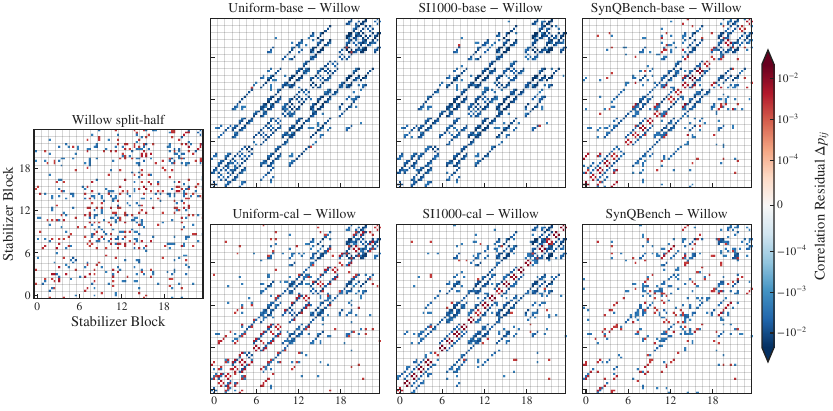}
    \caption{Residuals of the window-averaged detector correlation matrices
    relative to Willow: the Willow split-half reference (left), Uniform-base,
    SI1000-base, and \Name{}-base (top), and their calibrated counterparts
    (bottom). Entries below the $3\sigma$ finite-shot noise floor are omitted
    from the plots; the RMSEs use the full $216\times216$ matrices (Appendix~\ref{app:full-matrix-evaluation}).}
    \label{fig:full-correlation-matrices}
\end{figure}

Figure~\ref{fig:full-correlation-matrices} shows the residual of each synthetic model against Willow, next to a split-half reference that compares two halves of the Willow shots and thus shows the residual expected from finite sampling alone. Because all six models use the same error-correction circuit and gate schedule as Willow, their residuals concentrate on the repeated bands and off-diagonal blocks. These patterns reflect the fine-grained structure of the spatial, temporal, and directed spacetime correlations examined at Level~II. Uniform-base and SI1000-base underestimate these correlations almost everywhere, as their predominantly negative bands show. Calibration reduces this deficit but leaves residuals of both signs along the same bands, indicating that fitting a single global $p$ rescales the noise as a whole rather than reshaping it toward the hardware's correlation structure. \Name{}-base reaches a residual RMSE comparable to the calibrated baselines without any calibration ($1.80$ versus $1.75$--$2.07\times10^{-3}$), and calibration leaves \Name{} with the least structured residuals and the lowest RMSE ($1.44\times10^{-3}$). These improvements show that the gains extend from the calibrated correlation families to the broader organization of detector correlations.

\noindent\textbf{Summary.}
Across the three levels, calibrating a homogeneous model matches the overall noise scale of the hardware but not its structure, leaving the DER pattern and the correlation structure largely unchanged. Hardware-aware initialization recovers much of this structure, and statistics-guided calibration refines it further. The matrix-level results show that these gains extend beyond the calibrated correlation families to the broader organization of detector correlations.

\section{Downstream Value for Training and Evaluation} \label{sec:downstream}
\subsection{Experimental Protocol}

To assess how statistical fidelity translates into downstream value, we benchmark Transformer, GNN, CNN, and MLP decoders on the six synthetic noise models evaluated in Section~\ref{sec:fidelity}, yielding 24 trained decoders in total. Our experimental pipeline structures this assessment across three phases: \emph{Data Generation}, \emph{Training}, and \emph{Evaluation}. For each noise model, we generate $10^7$ synthetic shots for training alongside independent validation and test sets of $10^6$ shots each. To guarantee fair and controlled comparisons, training and checkpoint-selection protocols are held constant within each architecture family across all noise distributions. Architecture and configuration details are provided in Appendices~\ref{app:decoder-arch} and~\ref{app:exp-config}.

During training, early stopping and checkpoint selection rely exclusively on synthetic validation loss (minimum binary cross-entropy). After each epoch, we also record the LER on the $10{,}000$ held-out Willow shots of Section~\ref{sec:data-and-evaluation-metrics} for retrospective analysis only; these records never influence training or model selection. In the evaluation phase, selected checkpoints are evaluated on all six synthetic test sets and the held-out Willow shots, alongside an MWPM (PyMatching) baseline configured with a fixed, RL-optimized prior error model. Using shot-level LER (Eq.~\ref{eq:logical-error-rate}), we assess downstream training utility via hardware accuracy and evaluation fidelity via the sim-to-real LER gap. We complement this aggregate metric with a detailed analysis that compares all decoders on the same hardware shots, revealing how training on \Name{} changes decoding behavior.

\begin{figure}[t]
\centering
\includegraphics[width=\linewidth]{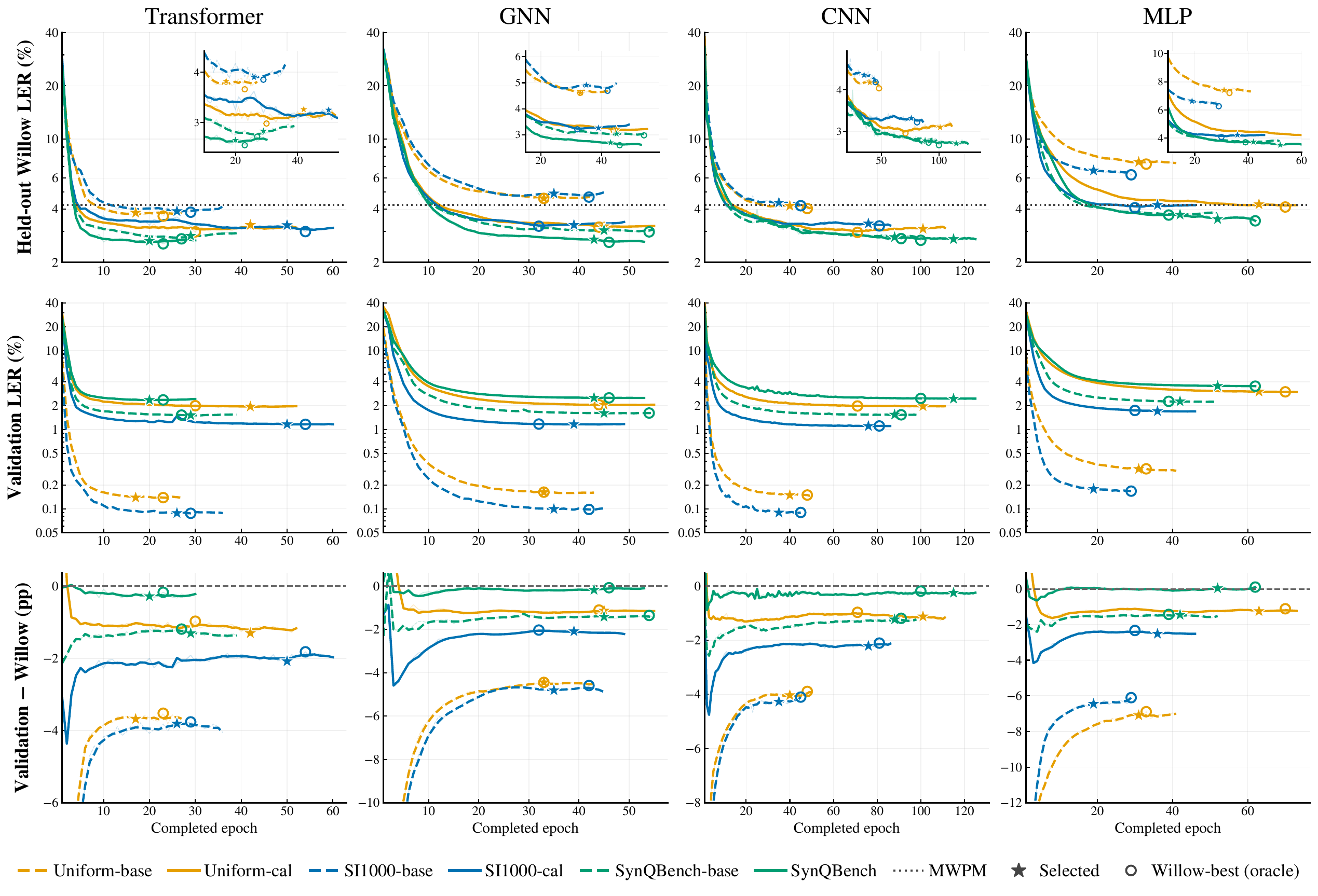}
\caption{Training trajectories of four decoder architectures (columns) on six training distributions; dashed lines denote the -base variants. Top: LER on the held-out Willow shots (log scale; insets linear), with the fixed MWPM reference (dotted). Middle: LER on each distribution's synthetic validation set. Bottom: validation minus Willow LER; negative values indicate optimistic synthetic estimates. Stars mark checkpoints selected by synthetic validation loss; hollow circles mark the lowest Willow LER of each run (oracle).}
\label{fig:downstream-training}
\end{figure}

\subsection{Training Utility and Evaluation Fidelity}

\textbf{Training on \Name improves decoding on real hardware.}
Figure~\ref{fig:downstream-training} compares learning trajectories across the four decoder architectures and six training distributions, with performance on the held-out Willow shots shown in the top row. At checkpoints selected by synthetic validation, training on \Name yields the lowest Willow LER for every architecture. It reduces LER by 30.6 to 52.5\% relative to Uniform-base and SI1000-base and by 12.6 to 18.7\% relative to Uniform-cal and SI1000-cal, with all eight improvements over the calibrated baselines statistically significant. All four decoders trained on \Name also outperform the fixed MWPM reference, which yields 4.23\% LER on the same shots. Calibrating the hardware-aware model further lowers the LER of all four architectures marginally, by 0.07 to 0.34 percentage points relative to \Name{}-base. Detailed selected-checkpoint results and cross-distribution LERs are provided in Appendix~\ref{app:downstream-results}.

Figure~\ref{fig:shot-level}(a)--(c) compares decoders of the same architecture shot by shot on the held-out Willow shots. Where they disagree with decoders trained on the calibrated baselines, \Name{}-trained decoders are correct 1.5 to 1.9 times as often, and they also outperform \Name{}-base for every architecture. Figure~\ref{fig:shot-level}(d) locates these gains by grouping shots by how many of seven reference decoders fail on them. On the 9,319 shots that all reference decoders decode correctly, training on \Name reduces the LER by 34 to 36\% relative to the calibrated baselines; the reduction remains 29 to 30\% on moderately difficult shots and falls to 7 to 9\% on the hardest ones. 

\begin{figure}[t]
\centering
\includegraphics[width=\linewidth]{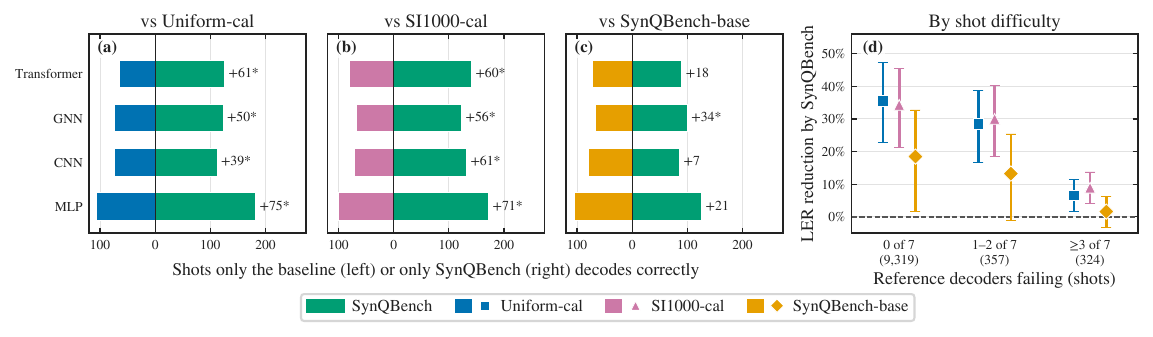}
\caption{Shot-level comparison on the held-out Willow shots. \textbf{(a)--(c)} Shots that only the \Name{}-trained decoder (right) or only the baseline-trained decoder of the same architecture (left) decodes correctly; numbers give their difference, and * marks significance under exact McNemar tests with Holm correction over 20 comparisons (adjusted $p<0.05$). \textbf{(d)} LER reduction from training on \Name{}, averaged over the four architectures, grouped by how many of seven reference decoders (MWPM with two priors and the five decoders released with the Willow data) fail on a shot; error bars are 95\% intervals.}
\label{fig:shot-level}
\end{figure}

\textbf{Checkpoint selection on \Name yields near-best observed performance.} 
Figure~\ref{fig:downstream-training} also allows a retrospective comparison with the lowest Willow LER observed in each run, an oracle choice unavailable in practice. The \Name{} checkpoints selected by synthetic validation remain within 0.1 percentage points of their oracle minima and outperform the oracle-best checkpoint of every baseline run in all 20 comparisons. Training on \Name{} also reaches the best LER of the calibrated baselines in 1.4 to 7.7 times fewer epochs (median 2.6).

\textbf{Validation on \Name closely reflects hardware performance during training.} 
The validation trajectories in the middle row of Figure~\ref{fig:downstream-training} reveal a different ordering from the hardware results, with \Name{} showing the highest validation LER although its decoders perform best on Willow. The bottom row explains this reversal. At the selected checkpoints, Uniform-base and SI1000-base underestimate the Willow LER by 3.7 to 7.1 percentage points, and the calibrated baselines and \Name{}-base still underestimate it by 1.1 to 2.5 points. For \Name{}, validation and Willow LERs differ by at most 0.3 points, so its validation LER reflects the error rates encountered on hardware, connecting its training benefit with its value for realistic decoder evaluation.

\begin{figure}[t]
\centering
\includegraphics[width=\linewidth]{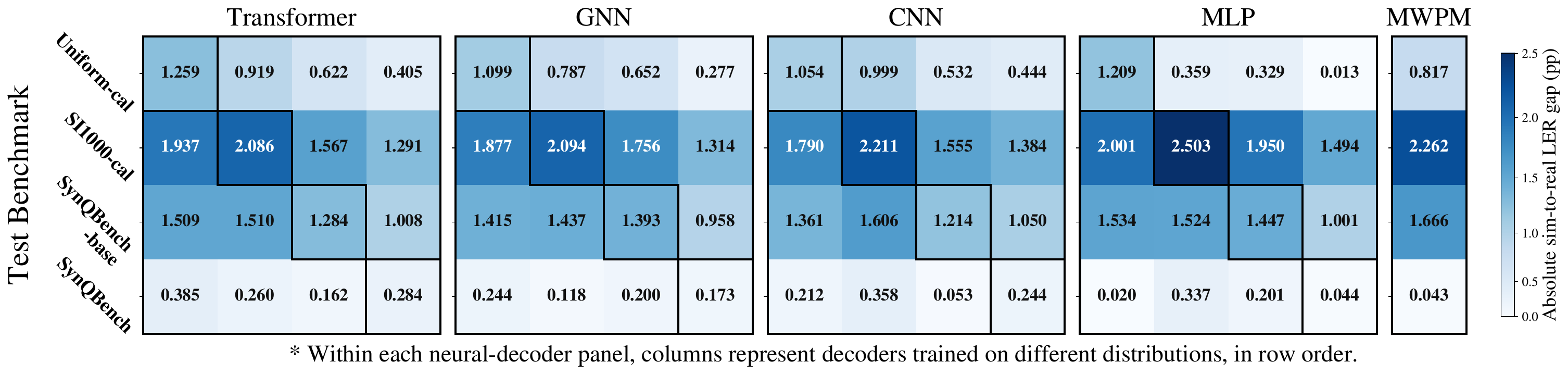}
\caption{Absolute sim-to-real LER gaps (pp) between each synthetic test benchmark (rows) and the held-out Willow shots, for decoders trained on each distribution. Outlined cells evaluate decoders on their training distribution; lighter cells indicate closer agreement on a shared power-law color scale. MWPM uses a fixed Willow RL-optimized prior DEM.}
\label{fig:downstream-evaluation}
\end{figure}

\textbf{Evaluation on \Name faithfully estimates performance across decoders.}
To examine whether this agreement extends beyond each decoder's training distribution, Figure~\ref{fig:downstream-evaluation} compares the sim-to-real gaps of the selected checkpoints across four of the six distributions, and Appendix~\ref{app:downstream-results} reports all six. Across the 24 neural decoders, \Name{} yields a mean gap of 0.23 percentage points, $3.3\times$ and $8.8\times$ smaller than those of Uniform-cal and SI1000-cal (0.75 and 1.99), and $16.2\times$ and $16.5\times$ smaller than those of Uniform-base and SI1000-base (3.65 and 3.72). Calibration thus narrows the gap of the homogeneous baselines but does not close it. The MWPM column shows the same agreement for a fixed algorithmic decoder, whose hardware LER \Name{} reproduces within 0.04 percentage points, compared with gaps of 0.82 and 2.26 for Uniform-cal and SI1000-cal.

A benchmark that estimates the average LER accurately can still rank decoders differently from the hardware and thus favor the wrong architecture or training distribution. Table~\ref{tab:benchmark-agreement} therefore compares each benchmark's ranking of the 18 Transformer, GNN, and CNN decoders, whose LERs are closely spaced, with their ranking on Willow. \Name{} reaches a Spearman correlation of 0.97 and orders 94.7\% of decoder pairs as Willow does, whereas calibration leaves the rankings of the homogeneous baselines essentially unchanged (0.69 for Uniform and 0.46 to 0.49 for SI1000). Calibrating a homogeneous model thus improves its average LER estimate without improving its ability to identify which decoder performs better on hardware, mirroring the unchanged DER pattern in Section~\ref{sec:fidelity}.

\begin{table}[htbp]
    \centering
    \fontsize{8}{10}\selectfont
    \caption{Agreement of each benchmark's decoder ranking with the ranking on held-out Willow shots, for the 18 Transformer, GNN, and CNN decoders. Spearman $\rho$ is shown with its 95\% paired-shot bootstrap interval; pair agreement is the fraction of decoder pairs ordered as on Willow.}
    \label{tab:benchmark-agreement}
    \setlength{\tabcolsep}{4pt}
    \begin{tabular}{lcccccc}
        \toprule
        & Uniform-base & SI1000-base & Uniform-cal & SI1000-cal & \Name{}-base & \textbf{\Name{}} \\
        \midrule
        Spearman $\rho$ & 0.69 & 0.46 & 0.69 & 0.49 & 0.86 & \textbf{0.97} \\
         & \scriptsize[0.59, 0.76] & \scriptsize[0.44, 0.57] & \scriptsize[0.60, 0.77] & \scriptsize[0.46, 0.60] & \scriptsize[0.81, 0.92] & \textbf{\scriptsize[0.91, 0.99]} \\
        Pair agreement & 75.0\% & 62.5\% & 75.7\% & 65.8\% & 86.2\% & \textbf{94.7\%} \\
        \bottomrule
    \end{tabular}
\end{table}

Overall, \Name provides both effective training data and a common evaluation benchmark, enhancing decoder performance on real hardware while yielding faithful estimates of real-world logical error rates and decoder rankings.

\section{Discussion and Conclusion} \label{sec:discussion}
\textbf{Applicability.}
The circuit-level formulation of \Name allows the benchmark to be extended beyond the Willow experiments studied here. Adaptation to other superconducting devices, such as Sycamore and IBM processors, requires mapping their hardware profiles to the target circuits and calibrating against available syndrome data. Platforms with different physical mechanisms, including neutral atoms, also share circuit-level abstractions for gate, preparation, measurement, and idle errors. These common abstractions offer opportunities to reuse components of our modeling framework while incorporating platform-specific effects. Appendix~\ref{app:cross-platform-profiles} summarizes representative hardware profiles across these platforms and their data sources. Similarly, although we adopt the surface code because of its extensive theoretical and experimental foundations, the circuit-based workflow can be adapted to other stabilizer codes with compatible syndrome-extraction circuits.

\textbf{Limitations.}
This extensibility rests on a deliberate tradeoff between physical detail and scalable benchmark generation. Our model approximates relaxation and dephasing through effective Pauli channels, while detailed treatment of decay dynamics, leakage, and crosstalk would require translating physical processes below the operation level into suitable circuit-level representations. Developing and validating these representations requires device-specific characterization and can complicate the use of efficient simulation tools for large-scale data generation. 

We therefore prioritize a shared modeling framework that captures hardware-relevant syndrome statistics while retaining efficient sampling and portability across devices.  Our empirical validation currently covers distance-$5$, $10$-round, $Z$-basis surface-code memory experiments on Willow, with one training run per decoder configuration. Future evaluations across broader hardware and code configurations will help establish how widely the observed benefits extend.

\textbf{Conclusion.}
We introduced \Name, a hardware-grounded synthetic benchmark that combines device-informed noise modeling, statistics-guided calibration, and scalable data generation. Evaluated on held-out hardware shots against both conventional and calibration-enhanced noise models, \Name improves agreement with hardware syndrome statistics, enhances neural decoder performance on real hardware, and narrows the gap between synthetic and experimental evaluation while preserving the hardware ranking of decoders. Together, these results position \Name as a standardized benchmark that supports effective training and faithful evaluation, providing a common foundation for reproducible neural QEC decoder development.

\subsection*{AI use statement}

In this work, we used generative AI tools to improve the clarity and readability of the manuscript and to support data analysis and software infrastructure development. The authors reviewed the AI-assisted text and analyses, and verified the AI-assisted infrastructure code through manual review, testing, and comparison with existing implementations. We take full responsibility for the final manuscript and associated research artifacts, including the accuracy and integrity of the reported results and conclusions.

\subsection*{Reproducibility statement}

We plan to release the \Name implementation as open-source software. The benchmark construction and protocol are described in Section~\ref{sec:noise}, while Appendix~\ref{app:model-details} provides detailed descriptions of the neural decoder architectures and relevant configurations used in our experiments.

\bibliography{ref}

@article{Gidney2021Honeycomb,
  title = {A Fault-Tolerant Honeycomb Memory},
  author = {Gidney, Craig and Newman, Michael and Fowler, Austin and Broughton, Michael},
  journal = {Quantum},
  volume = {5},
  pages = {605},
  year = {2021},
  month = dec,
  doi = {10.22331/q-2021-12-20-605},
  url = {https://quantum-journal.org/papers/q-2021-12-20-605/}
}

@article{Gidney2021Stim,
  title = {{Stim}: a fast stabilizer circuit simulator},
  author = {Gidney, Craig},
  journal = {Quantum},
  volume = {5},
  pages = {497},
  year = {2021},
  month = jul,
  doi = {10.22331/q-2021-07-06-497},
  url = {https://quantum-journal.org/papers/q-2021-07-06-497/}
}

@article{GoogleQuantumAI2023Sycamore,
  title = {Suppressing quantum errors by scaling a surface code logical qubit},
  author = {{Google Quantum AI}},
  journal = {Nature},
  volume = {614},
  number = {7949},
  pages = {676--681},
  year = {2023},
  month = feb,
  doi = {10.1038/s41586-022-05434-1},
  url = {https://www.nature.com/articles/s41586-022-05434-1}
}

@article{GoogleQuantumAI2025Willow,
  title = {Quantum error correction below the surface code threshold},
  author = {{Google Quantum AI and Collaborators}},
  journal = {Nature},
  volume = {638},
  number = {8052},
  pages = {920--926},
  year = {2025},
  month = feb,
  doi = {10.1038/s41586-024-08449-y},
  url = {https://www.nature.com/articles/s41586-024-08449-y}
}

@misc{Yan2026Rethink,
  title = {Rethink the Role of Neural Decoders in Quantum Error Correction},
  author = {Yan, Ge and Li, Shanchuan and Du, Yuxuan},
  year = {2026},
  eprint = {2605.12046},
  archivePrefix = {arXiv},
  primaryClass = {quant-ph},
  url = {https://arxiv.org/abs/2605.12046}
}

@misc{Manor2026SimToReal,
  title = {A Sim-to-Real Study of Surface-Code Decoder Benchmarking},
  author = {Manor, Shay J. and Erhili, Leila S. and Jebbouri, Yassine},
  year = {2026},
  eprint = {2609.04557},
  archivePrefix = {arXiv},
  primaryClass = {quant-ph},
  url = {https://arxiv.org/abs/2609.04557}
}

@article{Bausch2024,
  title = {Learning high-accuracy error decoding for quantum processors},
  volume = {635},
  ISSN = {1476-4687},
  DOI = {10.1038/s41586-024-08148-8},
  number = {8040},
  journal = {Nature},
  publisher = {Springer Science and Business Media LLC},
  author = {Bausch,  Johannes and Senior,  Andrew W. and Heras,  Francisco J. H. and Edlich,  Thomas and Davies,  Alex and Newman,  Michael and Jones,  Cody and Satzinger,  Kevin and Niu,  Murphy Yuezhen and Blackwell,  Sam and Holland,  George and Kafri,  Dvir and Atalaya,  Juan and Gidney,  Craig and Hassabis,  Demis and Boixo,  Sergio and Neven,  Hartmut and Kohli,  Pushmeet},
  year = {2024},
  month = Nov,
  pages = {834–840}
}

@article{Varsamopoulos_2017,
   title={Decoding small surface codes with feedforward neural networks},
   volume={3},
   ISSN={2058-9565},
   DOI={10.1088/2058-9565/aa955a},
   number={1},
   journal={Quantum Science and Technology},
   publisher={IOP Publishing},
   author={Varsamopoulos, Savvas and Criger, Ben and Bertels, Koen},
   year={2017},
   month=Nov, pages={015004} }

@article{aaronson2004improved,
  author  = {Aaronson, Scott and Gottesman, Daniel},
  title   = {Improved Simulation of Stabilizer Circuits},
  journal = {Physical Review A},
  volume  = {70},
  number  = {5},
  pages   = {052328},
  year    = {2004},
  doi     = {10.1103/PhysRevA.70.052328}
}

@article{geller2013efficient,
  author  = {Geller, Michael R. and Zhou, Zhongyuan},
  title   = {Efficient Error Models for Fault-Tolerant Architectures and the {Pauli} Twirling Approximation},
  journal = {Physical Review A},
  volume  = {88},
  number  = {1},
  pages   = {012314},
  year    = {2013},
  doi     = {10.1103/PhysRevA.88.012314}
}

@misc{Hu2025GraphQEC,
  title = {Efficient and Universal Neural-Network Decoder for Stabilizer-Based Quantum Error Correction},
  author = {Hu, Gengyuan and Ouyang, Wanli and Lu, Chao-Yang and Lin, Chen and Zhong, Han-Sen},
  year = {2025},
  eprint = {2502.19971},
  archivePrefix = {arXiv},
  primaryClass = {quant-ph},
  doi = {10.48550/arXiv.2502.19971},
  url = {https://arxiv.org/abs/2502.19971}
}

@misc{Gu2026Cascade,
  title = {Scalable Neural Decoders for Practical Fault-Tolerant Quantum Computation},
  author = {Gu, Andi and Bonilla Ataides, J. Pablo and Lukin, Mikhail D. and Yelin, Susanne F.},
  year = {2026},
  eprint = {2604.08358},
  archivePrefix = {arXiv},
  primaryClass = {quant-ph},
  doi = {10.48550/arXiv.2604.08358},
  url = {https://arxiv.org/abs/2604.08358}
}

@article{Terhal2015QEC,
  title = {Quantum error correction for quantum memories},
  author = {Terhal, Barbara M.},
  journal = {Reviews of Modern Physics},
  volume = {87},
  number = {2},
  pages = {307--346},
  year = {2015},
  publisher = {American Physical Society},
  doi = {10.1103/RevModPhys.87.307}
}

@article{Gottesman1998,
  title = {Theory of fault-tolerant quantum computation},
  author = {Gottesman, Daniel},
  journal = {Physical Review A},
  volume = {57},
  number = {1},
  pages = {127--137},
  year = {1998},
  publisher = {American Physical Society},
  doi = {10.1103/PhysRevA.57.127}
}

@article{Dennis2002,
  title = {Topological quantum memory},
  author = {Dennis, Eric and Kitaev, Alexei and Landahl, Andrew and Preskill, John},
  journal = {Journal of Mathematical Physics},
  volume = {43},
  number = {9},
  pages = {4452--4505},
  year = {2002},
  doi = {10.1063/1.1499754}
}

@inproceedings{Maurya2025DecoderBench,
  title     = {decoder-bench: Benchmarking Decoders for Quantum Error Correction},
  author    = {Maurya, Satvik and Viszlai, Joshua and Raveendran, Nithin and Das, Poulami and Tannu, Swamit},
  booktitle = {2025 IEEE International Symposium on Workload Characterization (IISWC)},
  year      = {2025},
  pages     = {286--295},
  doi       = {10.1109/IISWC66894.2025.00032}
}

@article{Meinerz2022Scalable,
  title   = {Scalable Neural Decoder for Topological Surface Codes},
  author  = {Meinerz, Kai and Park, Chae-Yeun and Trebst, Simon},
  journal = {Physical Review Letters},
  volume  = {128},
  pages   = {080505},
  year    = {2022},
  doi     = {10.1103/PhysRevLett.128.080505}
}

@misc{Gottesman1997,
  title = {Stabilizer Codes and Quantum Error Correction},
  author = {Gottesman, Daniel},
  year = {1997},
  eprint = {quant-ph/9705052},
  archivePrefix = {arXiv},
  primaryClass = {quant-ph},
  doi = {10.48550/arXiv.quant-ph/9705052},
  url = {https://arxiv.org/abs/quant-ph/9705052}
}

@article{Riste2015,
  title = {Detecting bit-flip errors in a logical qubit using stabilizer measurements},
  author = {Rist{\`e}, Diego and Poletto, Stefano and Huang, M.-Z. and Bruno, Alessandro and Vesterinen, Visa and Saira, O.-P. and DiCarlo, Leonardo},
  journal = {Nature Communications},
  volume = {6},
  pages = {6983},
  year = {2015},
  doi = {10.1038/ncomms7983}
}

@article{Varsamopoulos2020Comparing,
  title = {Comparing Neural Network Based Decoders for the Surface Code},
  author = {Varsamopoulos, Savvas and Bertels, Koen and Almudever, Carmen G.},
  journal = {IEEE Transactions on Computers},
  volume = {69},
  number = {2},
  pages = {300--311},
  year = {2020},
  doi = {10.1109/TC.2019.2948612},
  eprint = {1811.12456},
  archivePrefix = {arXiv},
  primaryClass = {quant-ph}
}

@misc{he2026paems,
  title        = {{PAEMS}: Precise and Adaptive Error Model for Superconducting Quantum Processors},
  author       = {He, S. and Cui, Y. and Liu, B. and Guo, K. and Wang, C.},
  year         = {2026},
  eprint       = {2603.29439},
  archivePrefix = {arXiv},
  primaryClass = {quant-ph},
  url          = {https://arxiv.org/abs/2603.29439}
}

@misc{GoogleQuantumAI2024Dataset,
  title = {Data for ``{Quantum} error correction below the surface code threshold''},
  author = {{Google Quantum AI and Collaborators}},
  year = {2024},
  month = aug,
  publisher = {Zenodo},
  version = {1.0.0},
  doi = {10.5281/zenodo.13273331},
  url = {https://zenodo.org/records/13273331},
  note = {Dataset}
}

@misc{cirq,
  author       = {{Cirq Developers}},
  title        = {{Cirq}},
  year         = {2021},
  howpublished = {GitHub repository},
  url          = {https://github.com/quantumlib/Cirq},
  note         = {cirq-google v1.3.0; Weber calibration snapshot dated
                  2021-11-03, file
                  \nolinkurl{weber_2021_11_03_calibration.json}},
  doi          = {10.5281/zenodo.4062499}
}

@article{gao2025zuchongzhi,
  author  = {Gao, Dongxin and Fan, Daojin and others},
  title   = {Establishing a New Benchmark in Quantum Computational Advantage
             with 105-qubit {Zuchongzhi} 3.0 Processor},
  journal = {Phys. Rev. Lett.},
  volume  = {134},
  pages   = {090601},
  year    = {2025},
  doi     = {10.1103/PhysRevLett.134.090601}
}

@misc{qiskitibmruntime,
  author       = {{IBM Quantum}},
  title        = {{Qiskit IBM Runtime}},
  year         = {2025},
  howpublished = {GitHub repository},
  url          = {https://github.com/Qiskit/qiskit-ibm-runtime},
  note         = {Version 0.43.1; FakeFez calibration snapshot dated
                  2025-02-26, file \url{props_fez.json}}
}

@misc{quantinuumhwspecs,
  author       = {{Quantinuum}},
  title        = {Quantinuum Hardware Specifications},
  year         = {2025},
  howpublished = {GitHub repository},
  url          = {https://github.com/CQCL/quantinuum-hardware-specifications}
}

@misc{reichardt2024atomcomputing,
  author       = {Reichardt, Ben W. and Paetznick, Adam and Aasen, David
                  and others},
  title        = {Fault-Tolerant Quantum Computation with a Neutral Atom
                  Processor},
  year         = {2024},
  howpublished = {arXiv preprint arXiv:2411.11822},
  url          = {https://arxiv.org/abs/2411.11822}
}

@article{radnaev2025infleqtion,
  author  = {Radnaev, A. G. and Chung, W. C. and Cole, D. C. and others},
  title   = {Universal Neutral-Atom Quantum Computer with Individual Optical
             Addressing and Nondestructive Readout},
  journal = {PRX Quantum},
  volume  = {6},
  pages   = {030334},
  year    = {2025},
  doi     = {10.1103/66s8-jj18}
}
\bibliographystyle{iclr2027_conference}

\appendix

\section{Detailed Hardware-Aware Noise Model}
\label{app:noise-model}

\subsection{Parameters in the Hardware Profile}
\label{app:HW Profiles}

For each physical qubit $i$, the hardware-aware noise model takes the
relaxation and dephasing times $T_{1,i}$ and $T_{2,i}$, the average single-qubit gate fidelity $F^{\mathrm{1q}}_i$, the single-qubit gate
duration $\tau^{\mathrm{1q}}_i$, and the readout duration
$\tau^{\mathrm{ro}}_i$. For each physical connection $(i,j)$, the
model takes a coupler-specific average two-qubit gate fidelity
$F^{\mathrm{2q}}_{ij}$ and gate duration
$\tau^{\mathrm{2q}}_{ij}$, allowing different physical couplers to exhibit
different error behavior in the simulation. Finally, the hardware profile also
provides state-preparation, measurement, and reset error probabilities for each
physical qubit, denoted by $p_i^{\mathrm{prep}}$, $p_i^{\mathrm{meas}}$, and
$p_i^{\mathrm{reset}}$, respectively. Table~\ref{tab:hardware-parameters}
summarizes the complete set of hardware parameters used by the model.

\begin{table}[H]
    \centering
    \caption{Hardware parameters used by the hardware-aware circuit-level noise model.}
    \label{tab:hardware-parameters}
    \small
    \renewcommand{\arraystretch}{1.15}
    \begin{tabular}{@{}p{0.12\linewidth}p{0.10\linewidth}p{0.48\linewidth}p{0.20\linewidth}@{}}
        \toprule
        Category & Symbol & Description & Applied at \\
        \midrule
        Qubit
        & $T_{1,i}$
        & Relaxation time of qubit $i$
        & Gate and idle \\
        Qubit
        & $T_{2,i}$
        & Dephasing time of qubit $i$
        & Gate and idle \\
        Qubit
        & $F_i^{\mathrm{1q}}$
        & Average single-qubit gate fidelity
        & Single-qubit gate \\
        Qubit
        & $\tau_i^{\mathrm{1q}}$
        & Single-qubit gate duration
        & Single-qubit gate \\
        Qubit
        & $\tau_i^{\mathrm{ro}}$
        & Readout duration
        & Readout \\
        Coupler
        & $F_{ij}^{\mathrm{2q}}$
        & Average two-qubit gate fidelity on connection $(i,j)$
        & Two-qubit gate \\
        Coupler
        & $\tau_{ij}^{\mathrm{2q}}$
        & Two-qubit gate duration on connection $(i,j)$
        & Two-qubit gate \\
        SPAM
        & $p_i^{\mathrm{prep}}$
        & Preparation error probability for qubit $i$
        & Preparation \\
        SPAM
        & $p_i^{\mathrm{meas}}$
        & Measurement error probability for qubit $i$
        & Measurement \\
        SPAM
        & $p_i^{\mathrm{reset}}$
        & Reset error probability for qubit $i$
        & Reset \\
        \bottomrule
    \end{tabular}
\end{table}

\subsection{Construction of Location-Specific Pauli Channels}
\label{app:pauli-channel-construction}

\paragraph{Relaxation and dephasing.}
Given the relaxation and dephasing times $T_1$ and $T_2$, the decoherence
accumulated during an operation or idle period of duration $\tau$ is described
by amplitude- and phase-damping channels.  To enable stabilizer-based classical simulation, we use their
Pauli-twirled approximation
\citep{aaronson2004improved,geller2013efficient},
which preserves the average gate fidelity of the original
decoherence channel. To enforce the physical constraint
$T_2\leq 2T_1$, we define
\begin{equation}
    \widetilde{T}_{2,i}=\min\!\left(T_{2,i},2T_{1,i}\right).
    \label{eq:effective-t2}
\end{equation}
For an interval of duration $\tau$, the corresponding Pauli error
probabilities are
\begin{equation}
    p_{X,i}(\tau)=p_{Y,i}(\tau)
    =\frac{1-\exp(-\tau/T_{1,i})}{4}, \qquad
    p_{Z,i}(\tau)
    =\frac{1-\exp(-\tau/\widetilde{T}_{2,i})}{2}-p_{X,i}(\tau).
    \label{eq:coherence-pauli-probabilities}
\end{equation}
These probabilities define the single-qubit channel
\begin{equation}
    \mathcal{P}_i(\tau)(\rho)
    =\left(1-p_{X,i}-p_{Y,i}-p_{Z,i}\right)\rho
    +p_{X,i}X\rho X+p_{Y,i}Y\rho Y+p_{Z,i}Z\rho Z,
    \label{eq:coherence-pauli-channel}
\end{equation}
where the dependence of the probabilities on $\tau$ is omitted on the
right-hand side for readability.

For a channel on a $D$-dimensional Hilbert space, average gate fidelity and
entanglement fidelity are related by
\begin{equation}
    F_{\mathrm{ent}}
    =\frac{(D+1)F_{\mathrm{avg}}-1}{D},
    \qquad
    F_{\mathrm{avg}}
    =\frac{D F_{\mathrm{ent}}+1}{D+1}.
    \label{eq:average-entanglement-fidelity}
\end{equation}
For the single-qubit Pauli channel in
Eq.~(\ref{eq:coherence-pauli-channel}), its identity-Pauli weight is its
entanglement fidelity,
\begin{equation}
    F^{\mathrm{coh}}_{\mathrm{ent},i}(\tau)
    =1-p_{X,i}(\tau)-p_{Y,i}(\tau)-p_{Z,i}(\tau),
\end{equation}
and its average coherence fidelity is therefore
\begin{equation}
    F^{\mathrm{coh}}_i(\tau)
    =\frac{2F^{\mathrm{coh}}_{\mathrm{ent},i}(\tau)+1}{3}.
    \label{eq:single-qubit-coherence-fidelity}
\end{equation}

\paragraph{Residual depolarizing channel.}
We use the mixing-parameter convention
\begin{equation}
    \mathcal{D}^{(D)}_r(\rho)
    =(1-r)\rho+r\frac{I_D}{D}.
    \label{eq:depolarizing-mixing-channel}
\end{equation}
If a coherence channel has average fidelity $F^{\mathrm{coh}}_{\ell}$,
then composition with Eq.~(\ref{eq:depolarizing-mixing-channel}) gives
\begin{equation}
    F_{\mathrm{avg}}
    \!\left(\mathcal{D}^{(D_\ell)}_{r_\ell}
    \circ\mathcal{P}_{\ell}\right)
    =(1-r_\ell)F^{\mathrm{coh}}_{\ell}
    +\frac{r_\ell}{D_\ell}.
\end{equation}
We consequently choose
\begin{equation}
    r_{\ell}=\max\!\left(
    0,
    \frac{D_{\ell}\left(F^{\mathrm{coh}}_{\ell}
    -F^{\mathrm{hw}}_{\ell}\right)}
    {D_{\ell}F^{\mathrm{coh}}_{\ell}-1}
    \right),
    \label{eq:residual-depolarizing}
\end{equation}
where $F^{\mathrm{hw}}_{\ell}$ is the hardware-reported average gate
fidelity. When $F^{\mathrm{hw}}_{\ell}\geq
F^{\mathrm{coh}}_{\ell}$, adding a depolarizing channel cannot increase the
fidelity, and we set $r_{\ell}=0$. We also set $r_{\ell}=0$ in the singular
case $D_{\ell}F^{\mathrm{coh}}_{\ell}=1$. This construction counts only the
residual error not already explained by $T_1$--$T_2$ decoherence.

Stim parameterizes its \texttt{DEPOLARIZE1} and
\texttt{DEPOLARIZE2} instructions by the total probability of applying a
non-identity Pauli. Accordingly, the depolarizing mixing channel in
Eq.~(\ref{eq:depolarizing-mixing-channel}) is implemented in Stim using
\begin{equation}
    p^{\mathrm{Stim}}_{\ell}
    =r_{\ell}\left(1-\frac{1}{D_{\ell}^{2}}\right),
    \qquad
    p^{\mathrm{Stim}}_{\mathrm{1q}}=\frac{3}{4}r_{\mathrm{1q}},
    \qquad
    p^{\mathrm{Stim}}_{\mathrm{2q}}=\frac{15}{16}r_{\mathrm{2q}}.
    \label{eq:stim-depolarizing-probability}
\end{equation}
Thus, \texttt{DEPOLARIZE1} applies each of $X,Y,Z$ with probability
$p^{\mathrm{Stim}}_{\mathrm{1q}}/3$, while \texttt{DEPOLARIZE2} distributes
$p^{\mathrm{Stim}}_{\mathrm{2q}}$ uniformly over the 15 non-identity
two-qubit Pauli operators.

\paragraph{Single-qubit gates.}
For a single-qubit operation $g$ on qubit $i$, the noisy operation is
represented as
\begin{equation}
    \mathcal{E}^{\mathrm{1q}}_{i,g}
    =\mathcal{D}^{(2)}_{r_{i,g}}
    \circ\mathcal{P}_i\!\left(\tau^{\mathrm{1q}}_{i,g}\right)
    \circ\mathcal{U}_g,
    \label{eq:single-qubit-noise}
\end{equation}
where $\mathcal{U}_g$ is the ideal gate,
$F^{\mathrm{coh}}_{i,g}=F_{\mathrm{avg}}
(\mathcal{P}_i(\tau^{\mathrm{1q}}_{i,g}))$,
$F^{\mathrm{hw}}_{i,g}=F_i^{\mathrm{1q}}$, and $D_{i,g}=2$ in
Eq.~(\ref{eq:residual-depolarizing}).

\paragraph{Two-qubit gates.}
For a native two-qubit operation $g$ on physical connection $(i,j)$, the
model applies
\begin{equation}
    \mathcal{E}^{\mathrm{2q}}_{ij,g}
    =\mathcal{D}^{(4)}_{r_{ij,g}}
    \circ\left[
    \mathcal{P}_i\!\left(\tau^{\mathrm{2q}}_{ij}\right)
    \otimes
    \mathcal{P}_j\!\left(\tau^{\mathrm{2q}}_{ij}\right)
    \right]
    \circ\mathcal{U}_{ij,g}.
    \label{eq:two-qubit-noise}
\end{equation}
We assume that the two qubits decohere independently, so their joint coherence channel is a tensor product. Entanglement fidelity is
multiplicative under tensor products. Hence
\begin{align}
    F^{\mathrm{coh}}_{\mathrm{ent},ij}
    &=F^{\mathrm{coh}}_{\mathrm{ent},i}
      F^{\mathrm{coh}}_{\mathrm{ent},j},\\
    F^{\mathrm{coh}}_{ij}
    &=\frac{4F^{\mathrm{coh}}_{\mathrm{ent},ij}+1}{5}.
    \label{eq:two-qubit-coherence-fidelity}
\end{align}
The residual mixing parameter is then obtained from
Eq.~(\ref{eq:residual-depolarizing}) using $D_{ij}=4$,
$F^{\mathrm{coh}}_{ij}$ from
Eq.~(\ref{eq:two-qubit-coherence-fidelity}), and the hardware-reported
average fidelity $F^{\mathrm{hw}}_{ij}=F^{\mathrm{2q}}_{ij}$.

\paragraph{Measurement, preparation, and reset.}
Measurement noise is represented as a basis-dependent Pauli error immediately
before an ideal measurement. Equivalently, if $m_i$ is the ideal measurement
outcome,
\begin{equation}
    \widetilde{m}_i=m_i\oplus b_i, \qquad
    b_i\sim\operatorname{Bernoulli}\!\left(p_i^{\mathrm{meas}}\right).
    \label{eq:measurement-noise}
\end{equation}
An $X$ error is applied before a $Z$-basis measurement, and a $Z$ error is
applied before an $X$-basis measurement. Preparation and reset errors are
inserted after the corresponding ideal operations as state flips with
probabilities $p_i^{\mathrm{prep}}$ and $p_i^{\mathrm{reset}}$, respectively.
While the ancillas are read out and reset, each data qubit $i$ idles and
receives the coherence channel $\mathcal{P}_i(\tau^{\mathrm{ro}}_i)$ of
Eq.~(\ref{eq:coherence-pauli-channel}).

\section{Detailed Statistics-Guided Calibration}
\label{app:calibration}

\subsection{Detector Statistics and Calibration Objectives}
\label{app:calibration-statistics}

\paragraph{Detector events and pairwise error probabilities.}
Let $x_{s,t}\in\{0,1\}$ denote the detector event of stabilizer $s$ in
round $t$. We compute all statistics over the bulk-round set $\mathcal{T}$,
excluding the first round and the final readout layer. For two detector events
$x_i$ and $x_j$, we define the pairwise error probability as
\begin{equation}
    p(x_i,x_j)
    =\frac{1}{2}-\frac{1}{2}
    \sqrt{1-
    \frac{4\left(\langle x_i x_j\rangle-\langle x_i\rangle\langle x_j\rangle\right)}
    {1-2\langle x_i\rangle-2\langle x_j\rangle+4\langle x_i x_j\rangle}},
    \label{eq:pairwise-error-probability}
\end{equation}
where the angle brackets denote empirical averages over shots. This quantity
estimates the probability that an independent error mechanism flips both
detectors.

\paragraph{Four families of detector statistics.}
Let $\mathcal{P}$ denote the set of stabilizer pairs that share a data qubit.
We define
\begin{equation}
    \begin{aligned}
        r_s
        &=\left\langle x_{s,t}\right\rangle_{t\in\mathcal{T}},
        &
        \tau_s
        &=\left\langle p(x_{s,t},x_{s,t+1})\right\rangle_t,\\
        \sigma_{ab}
        &=\left\langle p(x_{a,t},x_{b,t})\right\rangle_t,
        &
        \kappa_{a\rightarrow b}
        &=\left\langle p(x_{a,t},x_{b,t+1})\right\rangle_t,
        \qquad (a,b)\in\mathcal{P}.
    \end{aligned}
    \label{eq:detector-statistics}
\end{equation}
These four families are the detector-event rate $r_s$ of each stabilizer, the
temporal correlation $\tau_s$ of the same stabilizer across consecutive
rounds, the spatial correlation $\sigma_{ab}$ between neighboring stabilizers
in the same round, and the directed spacetime correlation
$\kappa_{a\rightarrow b}$ between neighboring stabilizers in consecutive
rounds.

\paragraph{Uncertainty-normalized residuals.}
For each statistic $S_k$, we express the synthetic--hardware mismatch in units
of the hardware uncertainty:
\begin{equation}
    z_k(\boldsymbol{\theta})
    =\frac{S_k^{\mathrm{syn}}(\boldsymbol{\theta})-
    \overline{S}_k^{\mathrm{hw}}}{\varsigma_k},
    \qquad
    \varsigma_k=\sqrt{\mathrm{SE}_k^2+\epsilon^2}.
    \label{eq:uncertainty-normalized-residual}
\end{equation}
Here, $\overline{S}_k^{\mathrm{hw}}$ is the mean estimated from the calibration
split of the hardware syndrome data, $\mathrm{SE}_k$ is its standard
error estimated from disjoint shards of that split, and
$\epsilon=5\times10^{-4}$ is a noise floor. Using the data partitions described
in Appendix~\ref{app:evaluation-metrics}, the calibration split is divided into
ten disjoint shards of $3{,}000$ shots, while the acceptance and held-out
evaluation splits are each divided into five shards of $2{,}000$ shots. For a split with
$S$ shards, we compute
\begin{equation}
    \mathrm{SE}_k
    =\frac{\operatorname{sd}\!\left(
    \widehat{S}_k^{(1)},\ldots,\widehat{S}_k^{(S)};\mathrm{ddof}=1
    \right)}{\sqrt{S}}.
    \label{eq:hardware-statistic-se}
\end{equation}
For detector-event rates, we additionally impose the scale floor
$\varsigma_k\leftarrow\max(\varsigma_k,0.002)$.

\paragraph{Robust calibration objectives.}
For $\delta=2$, the Huber loss is
\begin{equation}
    H_{\delta}(z)=
    \begin{cases}
        \frac{1}{2}z^2, & |z|\leq\delta,\\
        \delta\left(|z|-\frac{1}{2}\delta\right), & |z|>\delta.
    \end{cases}
    \label{eq:huber-loss}
\end{equation}
Let $\overline{H}_{\delta}(z_q)$ denote the arithmetic mean of this loss over
all residuals in statistic family $q$. We define the cross-stabilizer and
single-stabilizer objectives as
\begin{align}
    \mathcal{L}_{\mathrm{cross}}
    &=w\,\overline{H}_{\delta}(z_{\sigma})
    +(1-w)\,\overline{H}_{\delta}(z_{\kappa}),
    \label{eq:cross-stabilizer-objective}\\
    \mathcal{L}_{\mathrm{single}}
    &=0.85\,\overline{H}_{\delta}(z_{\tau})
    +0.15\,\overline{H}_{\delta}(z_r).
    \label{eq:single-stabilizer-objective}
\end{align}

The dynamic choice of $w$ is described in
Section~\ref{app:calibration-update}.

\subsection{Calibrated Parameter Groups}
\label{app:calibrated-parameter-groups}

We calibrate three groups of multiplicative noise parameters. Their structure
is chosen to keep the search low-dimensional while exposing noise mechanisms
with different effects on the detector statistics.

\paragraph{CZ-gate errors.}
For each physical CZ edge $e$, $\theta_{\mathrm{CZ}}$ scales its computational
error $\epsilon_e=1-F_e$. A CZ error may act on the ancilla qubit, the data
qubit, or both. An error on a data qubit can flip neighboring stabilizers in
the same round or the next round. An error on an ancilla qubit can directly
flip its measurement outcome or propagate to data qubits through the
remaining CZ gates. Consequently, CZ-gate errors primarily contribute to the
spatial and directed spacetime statistics $(\sigma,\kappa)$, with secondary
effects on temporal correlations.

\paragraph{Data-qubit idle noise.}
The parameters $\theta_{\mathrm{D}}$ multiply the idle channels of individual
data qubits at the end of each round and during ancilla measurement and reset.
These errors can flip stabilizers containing the affected data qubit within
the same round, contributing to $\sigma$ but not to $\kappa$. This group allows
the calibration to change same-round correlations without forcing the
cross-round correlations to move in the same direction.

\paragraph{Measurement and reset errors.}
The parameters $\theta_{\mathrm{T}}$ scale the measurement error $m_q$ and
reset error $\rho_q$ of each ancilla qubit. The parameterization includes one
multiplier for each stabilizer class (X/Z and boundary/interior), together with
individual multipliers for stabilizers with the largest temporal residuals.
For a selected subset, a contrast parameter $c$ scales the two error sources
as $m_q\leftarrow m_q e^c$ and $\rho_q\leftarrow\rho_q e^{-c}$. Measurement and
reset errors can flip the same stabilizer in two consecutive rounds, thereby
changing $(\tau,r)$ without directly creating correlations between different
stabilizers.

\subsection{Blockwise Calibration and Acceptance}
\label{app:calibration-update}

\paragraph{Alternating generations.}
We alternate between cross-stabilizer and single-stabilizer updates.
Cross-stabilizer updates consist of CZ and joint generations, both targeting
$\mathcal{L}_{\mathrm{cross}}$, whereas single-stabilizer updates are
implemented as time generations targeting $\mathcal{L}_{\mathrm{single}}$. A
CZ generation updates the four physical CZ edges whose nearby detector pairs
contribute most to $\mathcal{L}_{\mathrm{cross}}$. A joint generation updates
these CZ edges together with the data-qubit multipliers
$\theta_{\mathrm{D}}$, allowing the spatial and spacetime losses to move in
different directions. A time generation updates $\theta_{\mathrm{T}}$ and is
constrained not to increase
$\mathcal{L}_{\mathrm{cross}}$ by more than $1\%$. CZ and joint
generations are scheduled adaptively according to their recent loss reduction
per simulation, and a time generation is inserted after every $20$--$60$ CZ
generations.

\paragraph{Dynamic cross-stabilizer weight.}
At the start of every generation, we simulate the current parameters once
using the optimization seeds and evaluate the calibration-split losses
$L_{\mathrm{sp}}=\overline{H}_{\delta}(z_{\sigma})$ and
$L_{\mathrm{st}}=\overline{H}_{\delta}(z_{\kappa})$, where
$L_{\mathrm{st}}$ averages over all spacetime entries with $|\Delta t|=1$
without separating later and earlier entries. We then set
\begin{equation}
    w\leftarrow
    \operatorname{clip}\!\left(
    \frac{L_{\mathrm{sp}}}{L_{\mathrm{sp}}+L_{\mathrm{st}}},
    0.15,0.6
    \right),
    \label{eq:dynamic-cross-stabilizer-weight}
\end{equation}
falling back to $w_0=0.5$ when the denominator is zero. The weight is updated
once per generation and then held fixed during that generation's linearized
solve, line search, and accept/reject tests.

\paragraph{Robust Gauss--Newton update.}
Each generation updates a small parameter block. Because the parameters are
multiplicative, we work in log space and write
$\boldsymbol{\delta}=\Delta\log\boldsymbol{\theta}$. We estimate the Jacobian
$J$ of the block's statistics using central finite differences and solve
\begin{equation}
    \boldsymbol{\delta}^{\star}
    =\underset{\lVert\boldsymbol{\delta}\rVert_{\infty}\leq b}
    {\operatorname{arg\,min}}
    \left\lVert
    W^{1/2}\!\left(\widetilde{J}\boldsymbol{\delta}-\widetilde{z}\right)
    \right\rVert_2^2
    +\lambda\lVert\boldsymbol{\delta}\rVert_2^2.
    \label{eq:blockwise-gauss-newton}
\end{equation}
Here, $\widetilde{J}$ and $\widetilde{z}$ are the Jacobian and negative
residual scaled by the uncertainty and objective weights, $W$ contains the
Huber weights obtained by iteratively reweighted least squares, and the bound
$b$ defines an $\ell_\infty$ trust region. We use $\lambda=0.75$ and evaluate
the line-search candidates
$\boldsymbol{\theta}\leftarrow
{\boldsymbol{\theta}\odot\exp(\alpha\boldsymbol{\delta}^{\star})}$ for
$\alpha\in\{1/8,1/4,1/2,1\}$.

\paragraph{Proposal acceptance and stopping.}
The line search first selects a proposal on the calibration split. The best
proposal is then reevaluated on the disjoint acceptance split using two
independent simulation seeds and is retained only if the improvement persists
for both seeds. In a joint generation, if no line-search step is accepted
but at least one candidate improves the joint loss, we solve once more with
$w'=\max(0.15,w/2)$; this retry is not used for CZ generations. We define an
optimization sweep as one pass through the scheduled cross-stabilizer updates
followed by a time generation. Calibration stops after two consecutive sweeps
with no accepted update.

\section{Evaluation Metric Definitions}
\label{app:evaluation-metrics}

The Willow dataset contains $50{,}000$ hardware shots, which we partition into
$30{,}000$ calibration shots, $10{,}000$ acceptance shots, and $10{,}000$
held-out evaluation shots. The held-out evaluation split is not used for
parameter updates, update acceptance, or any other model-construction
decision. All reported hardware comparisons in Sections~\ref{sec:fidelity} and~\ref{sec:downstream} use only these $10{,}000$
held-out shots. In Section~\ref{sec:fidelity}, each synthetic model is evaluated using the same number of
independently generated shots; in Section~\ref{sec:downstream}, decoder checkpoints are selected on synthetic validation data only (Appendix~\ref{app:exp-config}).

\paragraph{Calibrated baselines.} Uniform-cal and SI1000-cal keep the structure of their homogeneous models and fit only the global error parameter $p$; for SI1000, all channel probabilities scale in proportion to $p$. We choose $p$ to minimize the MAE between the synthetic and Willow detector-event rates of the 24 stabilizers over the nine bulk rounds (Appendix~\ref{app:der-evaluation-metrics}) on the $30{,}000$ calibration shots, using a logarithmic coarse scan followed by a fine scan around the minimum. The fit yields $p=0.00257$ for Uniform and $p=0.0025$ for SI1000. Their MAEs are $1.11$ and $1.15$~pp on the calibration shots and $1.10$ and $1.15$~pp on the held-out shots, compared with 4.1--4.2~pp at $p=0.001$ (Section~\ref{sec:fidelity}).

\subsection{Detector-Event Rate Metrics}
\label{app:der-evaluation-metrics}

Let $D_{s,t}^{(n)}\in\{0,1\}$ denote the detector event observed at
stabilizer $s$ in measurement round $t$ for shot $n$. For an evaluation set
of $N$ shots, the detector-event rate (DER) of stabilizer--round cell $(s,t)$
is
\begin{equation}
    \widehat{f}_{s,t}
    =\frac{1}{N}\sum_{n=1}^{N}D_{s,t}^{(n)}.
    \label{eq:evaluation-der}
\end{equation}
For the stabilizer profile in Figure~\ref{fig:detector-event-rates}(a), we
average over the bulk-round set $\mathcal{T}$:
\begin{equation}
    \overline{f}_{s}
    =\frac{1}{|\mathcal{T}|}\sum_{t\in\mathcal{T}}\widehat{f}_{s,t}.
    \label{eq:evaluation-stabilizer-der}
\end{equation}

Let $\mathcal{C}$ denote the set of stabilizer--round cells used in the
held-out comparison, and let $\widehat{f}^{\mathrm{syn}}_c$ and
$\widehat{f}^{\mathrm{hw}}_c$ be the corresponding synthetic and hardware
DERs. We report the mean absolute error in percentage points as
\begin{equation}
    \operatorname{MAE}
    =\frac{100}{|\mathcal{C}|}
    \sum_{c\in\mathcal{C}}
    \left|\widehat{f}^{\mathrm{syn}}_c-\widehat{f}^{\mathrm{hw}}_c\right|.
    \label{eq:evaluation-der-mae}
\end{equation}
Pattern agreement is measured by the Pearson correlation coefficient
\begin{equation}
    r
    =\frac{
    \sum_{c\in\mathcal{C}}
    (\widehat{f}^{\mathrm{syn}}_c-\overline{f}^{\mathrm{syn}})
    (\widehat{f}^{\mathrm{hw}}_c-\overline{f}^{\mathrm{hw}})
    }{
    \sqrt{\sum_{c\in\mathcal{C}}
    (\widehat{f}^{\mathrm{syn}}_c-\overline{f}^{\mathrm{syn}})^2}
    \sqrt{\sum_{c\in\mathcal{C}}
    (\widehat{f}^{\mathrm{hw}}_c-\overline{f}^{\mathrm{hw}})^2}
    },
    \label{eq:evaluation-der-pearson}
\end{equation}
where $\overline{f}^{\mathrm{syn}}$ and $\overline{f}^{\mathrm{hw}}$ are the
means over $\mathcal{C}$. MAE measures absolute rate mismatch, whereas
Pearson $r$ measures agreement in the relative DER pattern across cells.

\subsection{Structured-Correlation Residuals}
\label{app:correlation-evaluation-metrics}

For each correlation family
$k\in\{\mathrm{space},\mathrm{time},\mathrm{spacetime}\}$, let
$\mathcal{F}_k$ denote the common set of features evaluated for both the
synthetic data and the held-out hardware data. Using the pairwise detector
statistics defined in Appendix~\ref{app:calibration-statistics}, we summarize
the mismatch for family $k$ by the mean absolute residual
\begin{equation}
    \operatorname{MAR}_k
    =\frac{1}{|\mathcal{F}_k|}
    \sum_{j\in\mathcal{F}_k}
    \left|c_j^{\mathrm{syn}}-c_j^{\mathrm{hw}}\right|,
    \label{eq:evaluation-correlation-mar}
\end{equation}
where $c_j^{\mathrm{syn}}$ and $c_j^{\mathrm{hw}}$ are the synthetic and
hardware values of correlation feature $j$, respectively. The same feature
set is used for all model comparisons within each family.

\subsection{Full and Window-Averaged Correlation Matrices}
\label{app:full-matrix-evaluation}

\paragraph{Full matrix and indexing.}
The nine bulk rounds and 24 stabilizers define 216 detector coordinates. We
order them with stabilizer as the major index and round as the minor index,
and form the signed detector correlation matrix
$C\in\mathbb{R}^{216\times216}$ with $C_{ij}=p(x_i,x_j)$, where
$p(x_i,x_j)$ is defined in Appendix~\ref{app:calibration-statistics}.

\paragraph{Round-window averaging.}
Let the time-ordered bulk rounds be $t_0,\ldots,t_8$. We partition them into
three nonoverlapping segments
$\mathcal{W}_q=\{t_{3q},t_{3q+1},t_{3q+2}\}$ for $q\in\{0,1,2\}$. More
generally, a trailing segment containing fewer than three rounds is discarded.
For each segment, we construct an index array by first traversing the 24
stabilizers and then the three rounds within that segment. Selecting these
indices on both axes produces an aligned submatrix
$C^{(q)}\in\mathbb{R}^{72\times72}$. Thus, entry $i$ in every segment
represents stabilizer $\lfloor i/3\rfloor$ and within-segment round
$i\bmod 3$.

Let $F_{ab}^{(q)}=\mathbf{1}[C_{ab}^{(q)}\ \text{is finite}]$ mark the finite
entries. Averaging the three submatrices elementwise while excluding NaN values
gives the displayed matrix
\begin{equation}
    \overline{C}_{ab}
    =\frac{\sum_{q=0}^{2}F_{ab}^{(q)}C_{ab}^{(q)}}
    {\sum_{q=0}^{2}F_{ab}^{(q)}},
    \label{eq:window-averaged-correlation-matrix}
\end{equation}
whenever the denominator is nonzero, and is NaN otherwise. We reset the main
diagonal to NaN after averaging. The associated 72 detector coordinates are
$(x_s,y_s,\ell)$, where $(x_s,y_s)$ is the coordinate of stabilizer $s$ and
$\ell\in\{0,1,2\}$ is the round within a segment. These coordinates are used
to re-estimate the finite-shot noise floor for the averaged matrix.

\paragraph{Masking and comparison metrics.}
The window-averaged matrices are displayed after applying the $3\sigma$ finite-shot noise mask, with the same threshold for every synthetic--hardware comparison. The comparison metrics are computed on the full matrices: let $\mathcal{M}$ denote the set of off-diagonal entries of the $216\times216$ matrix, common to all models. We vectorize these entries as
$\mathbf{c}^{\mathrm{syn}}=\nobreak
\operatorname{vec}_{\mathcal{M}}(C^{\mathrm{syn}})$ and
$\mathbf{c}^{\mathrm{hw}}=\nobreak
\operatorname{vec}_{\mathcal{M}}(C^{\mathrm{hw}})$.

Pattern agreement is measured by the Pearson correlation
\begin{equation}
    r=\operatorname{corr}\!\left(
    \mathbf{c}^{\mathrm{syn}},\mathbf{c}^{\mathrm{hw}}
    \right),
    \label{eq:evaluation-matrix-pearson}
\end{equation}
Absolute matrix mismatch is measured by the MAE and RMSE,
\begin{align}
    \operatorname{MAE}
    &=\frac{1}{|\mathcal{M}|}
    \sum_{(i,j)\in\mathcal{M}}
    \left|C_{ij}^{\mathrm{syn}}-
    C_{ij}^{\mathrm{hw}}\right|,
    \label{eq:evaluation-matrix-mae}\\
    \operatorname{RMSE}
    &=\sqrt{\frac{1}{|\mathcal{M}|}
    \sum_{(i,j)\in\mathcal{M}}
    \left(C_{ij}^{\mathrm{syn}}-
    C_{ij}^{\mathrm{hw}}\right)^2}.
    \label{eq:evaluation-matrix-rmse}
\end{align}
We also report the mean absolute correlation magnitude of each matrix,
\begin{equation}
    \operatorname{Mean}|p|
    =\frac{1}{|\mathcal{M}|}
    \sum_{(i,j)\in\mathcal{M}}\left|C_{ij}\right|.
    \label{eq:evaluation-matrix-mean-magnitude}
\end{equation}

\begin{table}[H]
    \centering
    \fontsize{8}{10}\selectfont
    \caption{Matrix-level agreement with the held-out Willow detector correlation matrix, computed over all off-diagonal entries of the full $216\times216$ matrices. MAE, RMSE, and mean $|p|$ are in units of $10^{-3}$; mean $|p|$ is the average absolute correlation of each model (of Willow in the split-half row).}
    \label{tab:full-matrix-comparison}
    \begin{tabular}{@{}lcccc@{}}
        \toprule
        Model & Pearson $r$ $\uparrow$ & MAE $\downarrow$ & RMSE $\downarrow$ & Mean $|p|$ \\
        \midrule
        Uniform-base & 0.813 & 1.11 & 2.35 & 0.42 \\
        SI1000-base & 0.738 & 1.13 & 2.39 & 0.42 \\
        Uniform-cal & 0.813 & 1.15 & 1.75 & 1.14 \\
        SI1000-cal & 0.735 & 1.24 & 2.07 & 1.13 \\
        \Name{}-base & 0.802 & 1.15 & 1.80 & 1.14 \\
        \textbf{\Name{}} & \textbf{0.881} & \textbf{1.07} & \textbf{1.44} & 1.26 \\
        \midrule
        Willow split-half (noise reference) & -- & 0.72 & 0.94 & 1.27 \\
        \bottomrule
    \end{tabular}
\end{table}

For the hardware-only sampling reference in
Figure~\ref{fig:full-correlation-matrices}, we divide the held-out hardware
shots into two disjoint halves, apply the same round-window averaging procedure
to each half, and plot their difference. This split-half residual estimates
the matrix variation expected from finite sampling and is not used in model
construction or calibration. Table~\ref{tab:full-matrix-comparison} reports the
metrics of half this difference on the full matrices, which approximates comparing one half with the full held-out set.

\begin{figure}[H]
    \centering
    \includegraphics[width=\linewidth]{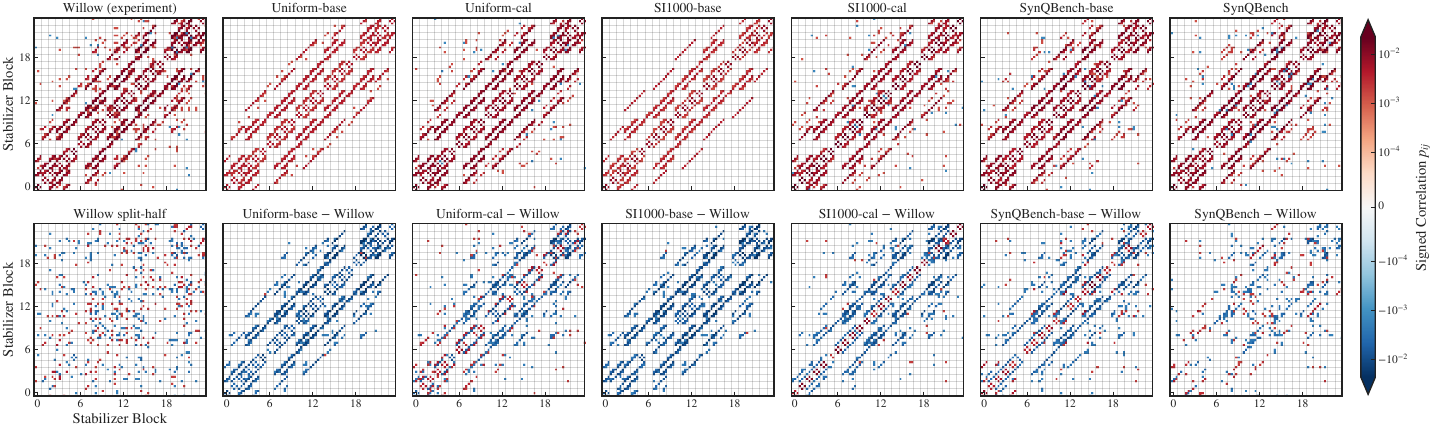}
    \caption{Window-averaged detector correlation matrices of Willow and all six
    models on the held-out split (top), and their residuals relative to Willow
    next to the Willow split-half reference (bottom). Entries below the $3\sigma$
    finite-shot noise floor are omitted. Figure~\ref{fig:full-correlation-matrices}
    shows the residual panels in the main text.}
    \label{fig:all-correlation-matrices}
\end{figure}

\section{Decoder and Training Details} \label{app:model-details}
\subsection{Decoding Task and Notation}

We use the decoding task defined in Sec.~\ref{sec:background}. For a single shot, the detector-event record and logical target are \(\mathbf{s}\in\{0,1\}^{D}\) and \(\mathbf{y}\in\{0,1\}^{k}\), where \(D\) is the number of detector events and \(k\) is the number of measured logical observables. For neural-network training, a batch of \(B\) shots is represented as
\begin{equation}
\mathbf{S}\in\{0,1\}^{B\times D},
\qquad
\mathbf{Y}\in\{0,1\}^{B\times k}.
\end{equation}

All decoder-specific input representations are constructed deterministically from \(\mathbf{S}\) together with the circuit or a validated code layout, and are independent of the target labels \(\mathbf{Y}\). We additionally use \(T\) for the number of temporal detector slices, \(N_c\) for the number of check or stabilizer tracks, \(N_q\) for the number of data-qubit nodes, and \(H\times W\) for the detector-lattice dimensions.

Each neural decoder maps an input batch to one logit for each measured logical observable, \(\mathbf{Z}=\nobreak f_{\theta}(\mathbf{S})\in\nobreak\mathbb{R}^{B\times k}\), where \(\theta\) denotes the trainable parameters. Hard logical predictions are obtained as \(\hat{Y}_{ij}=\nobreak\mathbf{1}\!\left[Z_{ij}\geq 0\right]\), where \(\mathbf{1}[\cdot]\) is the indicator function. We train the decoder by minimizing the mean binary cross-entropy (BCE) loss, where \(\sigma(\cdot)\) denotes the sigmoid function:
\begin{equation}
\mathcal{L}_{\mathrm{BCE}}
=
-\frac{1}{Bk}
\sum_{i=1}^{B}\sum_{j=1}^{k}
\left[
Y_{ij}\log\sigma(Z_{ij})
+
(1-Y_{ij})\log\!\left(1-\sigma(Z_{ij})\right)
\right].
\label{eq:bce-loss}
\end{equation}

At evaluation time, the resulting hard predictions are scored using the shot-level logical error rate defined in Eq.~(\ref{eq:logical-error-rate}), with a shot counted as a logical failure whenever at least one measured logical observable is predicted incorrectly.

\subsection{Neural Decoder Architectures}
\label{app:decoder-arch}

Neural QEC decoders differ in the inductive biases through which they represent and aggregate syndrome information. These biases determine how geometric locality, parity-check connectivity, and correlations between distant detectors enter the decoding process. We consider four representative architectural families, characterized by their principal operations for modeling spatial relationships.

\textbf{Transformer.}
The Transformer decoder maps the detector record into recurrent stabilizer
tracks, following the decoding framework introduced in AlphaQubit by~\citet{Bausch2024}. Its padded transport tensor has shape
\begin{equation}
\mathbf{S}
\in
\{0,1\}^{B\times T\times N_{\max}},
\end{equation}
and an activity mask maps each temporal row to stable check identities.
The binary value at each active check is projected to a 256-dimensional
representation, augmented with a learned check-identity embedding, and
refined by two residual MLP layers.

The recurrent state contains one learned 256-dimensional initial vector per
check. At each temporal row, a shared GRUCell updates the active checks. The
updated states then pass through three Transformer blocks. Each block contains
pre-normalized four-head self-attention with key and value dimension 32 per
head, giving a total attention projection dimension of 128. The attention
sublayer is followed by a pre-normalized gated feed-forward network,
\[
\operatorname{GatedFFN}(\mathbf{x})
=
W_o\!\left[
\operatorname{GELU}(\mathbf{g})\odot\mathbf{c}
\right],
\qquad
(\mathbf{g},\mathbf{c})
=
\operatorname{split}(W_i\mathbf{x}),
\]
where
\[
W_i:\mathbb{R}^{256}\rightarrow\mathbb{R}^{1536},
\qquad
W_o:\mathbb{R}^{768}\rightarrow\mathbb{R}^{256}.
\]
Both sublayers use residual connections. A learned scalar initialized to
0.1 gates the Transformer-block contribution to the recurrent state.

The final check representations are mapped to data-qubit representations
according to the circuit-derived geometry. Logical supports then aggregate
these representations into one feature vector per logical observable,
followed by residual readout layers and a final linear projection to the
corresponding logical logit.

\begin{table}[t]
\centering
\caption{Transformer architecture.}
\label{tab:transformer_architecture}
\begin{tabularx}{\linewidth}{>{\raggedright\arraybackslash}p{0.21\linewidth} Y Y}
\toprule
\textbf{Stage}
& \textbf{Layer}
& \textbf{Dimension or setting} \\
\midrule
Input
& Detector transport
& $B\times T\times N_{\max}$ \\
Embedding
& Linear + identity embedding
& $1\rightarrow256$ \\
Refinement
& Residual MLP
& 2 layers, dimension 256 \\
Temporal
& GRUCell
& $256\rightarrow256$ \\
Backbone
& Transformer block
& 3 blocks \\
Attention
& Multi-head self-attention
& 4 heads, key/value dimension 32 \\
Feed-forward
& Gated FFN
& $256\rightarrow1536\rightarrow256$ \\
Projection
& Geometry mapping
& $256\rightarrow32$ \\
Pooling
& Logical-support pooling
& $B\times k\times32$ \\
Readout
& Residual MLP
& 4 layers, inner dimension 64 \\
Output
& Linear
& $32\rightarrow1$ \\
\bottomrule
\end{tabularx}
\end{table}

\textbf{Graph Neural Network (GNN).} The GNN decoder constructs a Tanner graph containing check nodes, data-qubit nodes, check-to-data incidence edges, and data-to-logical support edges, following the graph-based representation of GraphQEC~\citep{Hu2025GraphQEC}. Detector events are partitioned into initial, repeated-cycle, and terminal slices, denoted by \(S_{\mathrm{init}}\), \(S_{\mathrm{cycle}}\), and \(S_{\mathrm{readout}}\), respectively.

Each binary check value is embedded into a 64-dimensional representation and combined with a learned node-position embedding. The graph encoder performs three bidirectional Tanner message-passing layers with untied parameters. For a directed edge from source \(u\) to target \(v\), the message network receives
\[
\left[
\mathbf{h}_u,\,
\mathbf{h}_v,\,
\mathbf{h}_u\odot\mathbf{h}_v,\,
|\mathbf{h}_u-\mathbf{h}_v|
\right].
\]

Check-to-data and data-to-check message networks use dimensions \(4d\rightarrow2d\rightarrow d\), while residual node-update networks use \(2d\rightarrow4d\rightarrow d\). Messages are degree-normalized at the target node, and the residual updates use SiLU activations and LayerNorm.

The cycle encoder maps the 64-dimensional graph features to 128-dimensional data-node states. A GRUCell updates one recurrent state per data node over the initial and repeated-cycle slices. Two graph-mixer layers then exchange information between data nodes that share a Tanner check, with a learned scalar initialized to 0.1 gating the mixer contribution.

The terminal slice is encoded independently with dimension 64. The recurrent cycle state is projected from 128 to 64 dimensions, updated by a second GRUCell, and processed by twelve data-node graph-mixer layers, with a second scalar gate initialized to 0.1.

For logical observable \(j=1,\ldots,k\), the final data-node states are aggregated over the circuit-derived logical support \(\mathcal{S}_j\) using an elementwise product,
\[
\mathbf{g}_j
=
\prod_{q\in\mathcal{S}_j}
\tanh(\mathbf{h}_q).
\]

A residual SwiGLU layer is then followed by an RMS-normalized two-layer readout MLP with hidden dimension 128, producing one logit per logical observable.

\begin{table}[t]
\centering
\caption{GNN architecture.}
\label{tab:gnn_architecture}
\begin{tabularx}{\linewidth}{>{\raggedright\arraybackslash}p{0.21\linewidth} Y Y}
\toprule
\textbf{Stage}
& \textbf{Layer}
& \textbf{Dimension or setting} \\
\midrule
Input
& Embedding + position embedding
& $2\rightarrow64$ \\
Graph encoding
& Tanner message passing
& 3 layers, dimension 64 \\
Cycle projection
& RMSNorm + Linear
& $64\rightarrow128$ \\
Cycle recurrence
& GRUCell
& $128\rightarrow128$ \\
Cycle mixing
& Graph mixer
& 2 layers, dimension 128 \\
Terminal projection
& RMSNorm + Linear
& $64\rightarrow64$ \\
Terminal recurrence
& Projection + GRUCell
& $128\rightarrow64$ \\
Terminal mixing
& Graph mixer
& 12 layers, dimension 64 \\
Logical aggregation
& Support product + SwiGLU
& Dimension 64 \\
Output
& RMSNorm + MLP
& $64\rightarrow128\rightarrow1$ \\
\bottomrule
\end{tabularx}
\end{table}

\textbf{Convolutional Neural Network (CNN).}
The CNN decoder maps the binary detector record to a validated detector lattice. Each
lattice site represents padding, no event, or event, producing an integer
tensor
\begin{equation}
\mathbf{S}
\in
\{0,1,2\}^{B\times T\times P\times H\times W},
\end{equation}
where $P$ indexes check planes. A three-entry embedding maps each lattice
site to a 64-dimensional representation.

The backbone consists of six factorized residual blocks. Each block first
projects the 64-dimensional representation to dimension 32, applies the
spatial convolution independently to each temporal slice, and then applies a
centered width-three temporal convolution independently at each spatial
site. A final pointwise projection restores the representation to dimension
64. Batch normalization and SiLU activations are applied within each block.

The residual update is
\begin{equation}
\mathbf{X}_{\ell+1}
=
\left(
\mathbf{X}_{\ell}
+
\frac{F_{\ell}(\mathbf{X}_{\ell})}{\sqrt{12}}
\right)
\odot \mathbf{M},
\end{equation}
where $\mathbf{M}$ masks invalid lattice sites. The spatial operator is a
checkerboard-aware $3\times3$ two-site convolution defined by the validated
detector geometry~\citep{Gu2026Cascade}.

Circuit-derived detector-to-data incidence and logical supports aggregate
the backbone features into
\begin{equation}
\mathbf{H}
\in
\mathbb{R}^{B\times k\times T\times64}.
\end{equation}
For each logical observable, a one-layer GRU with input and hidden dimension
64 processes the temporal sequence. A final linear layer maps the recurrent
state to the corresponding logical logit.

\begin{table}[t]
\centering
\caption{CNN architecture.}
\label{tab:cnn_architecture}
\begin{tabularx}{\linewidth}{>{\raggedright\arraybackslash}p{0.21\linewidth} Y Y}
\toprule
\textbf{Stage}
& \textbf{Layer}
& \textbf{Dimension or setting} \\
\midrule
Input
& Detector lattice
& $B\times T\times P\times H\times W$ \\
Embedding
& Token embedding
& $3\rightarrow64$ \\
Backbone $\times6$
& Pointwise projection
& $64\rightarrow32$ \\
Backbone $\times6$
& Spatial convolution
& $3\times3$, dimension 32 \\
Backbone $\times6$
& Temporal convolution
& Kernel 3, dimension 32, centered \\
Backbone $\times6$
& Pointwise projection
& $32\rightarrow64$ \\
Pooling
& Logical-support aggregation
& $B\times k\times T\times64$ \\
Temporal readout
& GRU
& $64\rightarrow64$, one layer \\
Output
& Linear
& $64\rightarrow1$ \\
\bottomrule
\end{tabularx}
\end{table}

\textbf{Multilayer Perceptron (MLP).}
The MLP decoder is a structure-free reference model that consumes the flattened
binary detector-event vector directly, without an explicit spatial or graph
representation~\citep{Varsamopoulos_2017}. The input is projected from dimension $D$ to 512, followed
by LayerNorm, GELU, and dropout with probability 0.1.

The resulting 512-dimensional representation passes through six residual
MLP blocks. Each block contains two 512-dimensional linear layers with
LayerNorm, GELU, and dropout, followed by an identity residual connection.
A final linear layer maps the hidden representation to $k$ logical logits.

\begin{table}[t]
\centering
\caption{MLP architecture.}
\label{tab:mlp_architecture}
\begin{tabularx}{\linewidth}{>{\raggedright\arraybackslash}p{0.21\linewidth} Y Y}
\toprule
\textbf{Stage}
& \textbf{Layer}
& \textbf{Dimension or setting} \\
\midrule
Input
& Flatten
& $B\times D$ \\
Projection
& Linear + LayerNorm + GELU
& $D\rightarrow512$, dropout 0.1 \\
Backbone $\times6$
& Residual MLP
& $512\rightarrow512\rightarrow512$ \\
Readout
& Linear
& $512\rightarrow k$ \\
\bottomrule
\end{tabularx}
\end{table}

\subsection{Experimental Configuration}
\label{app:exp-config}

Table~\ref{tab:training_hyperparameters} summarizes the training hyperparameters. All models are trained with AdamW using binary cross-entropy with logits. The learning rate follows a linear warmup and cosine-decay schedule. Gradient clipping and exponential moving-average weights are used throughout training.

\begin{table}[t]
\centering
\caption{Training hyperparameters for the SynQBench benchmark.}
\label{tab:training_hyperparameters}
\begin{tabular*}{\linewidth}{@{\hspace{\tabcolsep}\extracolsep{\fill}}llll}
\toprule
\textbf{Hyperparameter} & \textbf{Value} & \textbf{Hyperparameter} & \textbf{Value} \\
\midrule
Optimizer & AdamW & Batch size & $768\times4$ (effective 3,072) \\
Learning rate & $10^{-4}$ & Epochs & 200 (maximum) \\
LR schedule & Cosine decay & Early stopping patience & 10 \\
Warmup epochs & 5 & Gradient clipping & 1.0 \\
Decay end epoch & 150 & Loss function & BCEWithLogitsLoss \\
Minimum LR & $10^{-5}$ & EMA decay & 0.999 \\
Weight decay & $2\times10^{-5}$ & Precision & BF16 \\
\bottomrule
\end{tabular*}
\end{table}

Table~\ref{tab:evaluation_configuration} summarizes the evaluation protocol. 
Decoder checkpoints are selected exclusively using the matched-noise synthetic validation set. After each epoch, we also record the LER on the $10{,}000$ held-out Willow shots (Appendix~\ref{app:evaluation-metrics}) for retrospective analysis only; these records influence neither training, early stopping, nor checkpoint selection. Final checkpoints are evaluated on the independent synthetic test sets of all six noise distributions and on the same held-out Willow shots. Each combination of training distribution and architecture is trained once. Logical error rate (LER) is reported as the primary metric with 95\% Wilson confidence intervals. MWPM serves as the reference decoder, with the Willow RL-optimized detector error model (DEM) used as the primary real-data baseline.

\paragraph{Statistical comparisons.} Because all decoders are evaluated on the same held-out shots, we compare two decoders with an exact two-sided McNemar test on the shots that exactly one of them decodes correctly, and correct the 20 comparisons between \Name{} and the other five training distributions (four architectures each) with the Holm procedure. Intervals for aggregate quantities, such as the mean sim-to-real gaps and Spearman correlations, come from a paired-shot bootstrap that resamples the held-out shots jointly for all decoders (2{,}000 replicates), with synthetic test LERs held fixed. Log-loss is the mean negative log-likelihood that a decoder assigns to the true logical outcome; its temperature-scaled version fits one temperature per decoder on four of five folds of the held-out shots and scores the remaining fold.

\begin{table}[t]
\centering
\caption{Evaluation protocol for the SynQBench benchmark.}
\label{tab:evaluation_configuration}
\begin{tabularx}{\linewidth}{l Y}
\toprule
\textbf{Configuration} & \textbf{Value} \\
\midrule
Code & Surface code, $d=5$, 10 rounds, Z basis \\
Validation set & $10^6$ matched-noise simulated shots \\
Test set & $10^6$ held-out simulated shots per noise distribution \\
Cross-noise evaluation & Six simulated noise distributions \\
Real-data evaluation & $10^4$ held-out Willow shots \\
Checkpoint selection & Minimum validation loss \\
Evaluation frequency & Once per epoch \\
Primary metric & Logical error rate (LER) \\
Training runs & One per configuration \\
Uncertainty & 95\% Wilson interval; paired-shot bootstrap \\
Significance test & Exact McNemar test with Holm correction \\
Decision threshold & Zero logit \\
Reference decoder & MWPM \\
Real-data reference & Willow RL-optimized DEM \\
\bottomrule
\end{tabularx}
\end{table}

\subsection{Detailed Downstream Results}
\label{app:downstream-results}

\begin{figure}[!htbp]
\centering
\includegraphics[width=\linewidth]{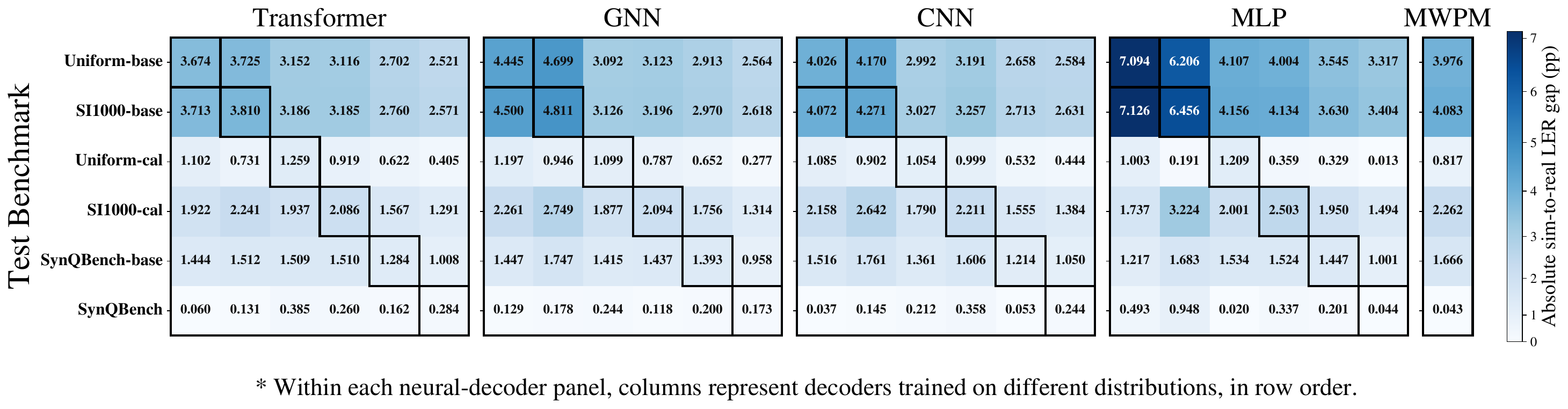}
\caption{Absolute sim-to-real LER gaps (pp) of all six synthetic test benchmarks (rows) on the held-out Willow shots, for decoders trained on each distribution, on a shared power-law color scale. Figure~\ref{fig:downstream-evaluation} shows the $4\times4$ block without Uniform-base and SI1000-base.}
\label{fig:transfer-gap-6x6}
\end{figure}

Tables~\ref{tab:downstream-transfer-transformer}--\ref{tab:downstream-transfer-mlp} report the LERs of all 24 synthetically selected checkpoints on the six synthetic test sets and the held-out Willow shots, and Table~\ref{tab:downstream-fixed-mwpm} reports the corresponding evaluations of the fixed MWPM decoder. Figure~\ref{fig:transfer-gap-6x6} shows the resulting sim-to-real gaps for all six benchmarks, complementing Figure~\ref{fig:downstream-evaluation} with Uniform-base and SI1000-base, and Table~\ref{tab:gap-intervals} reports their means over the 24 decoders with 95\% paired-shot bootstrap intervals. \Name{} is the closest benchmark for 22 of the 24 decoders. Table~\ref{tab:epochs-to-reach} details the training efficiency reported in Section~\ref{sec:downstream}: the \Name{}-trained decoder reaches the best held-out LER of each calibrated baseline 1.4 to 7.7 times earlier than that baseline attains it.

\begin{figure}[H]
\centering
\includegraphics[width=\linewidth]{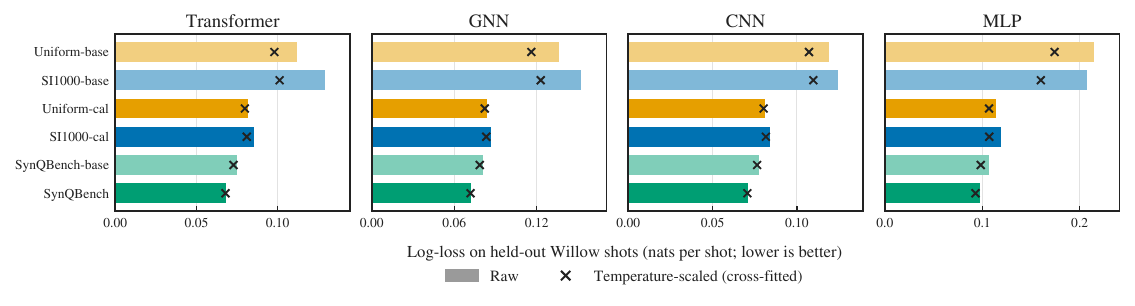}
\caption{Log-loss of the selected decoders on the held-out Willow shots (lower is better). Bars show the raw log-loss and crosses the log-loss after cross-fitted temperature scaling.}
\label{fig:confidence}
\end{figure}

\paragraph{Prediction confidence.} Figure~\ref{fig:confidence} compares the log-loss of all 24 decoders on the held-out Willow shots. \Name{}-trained decoders have the lowest log-loss for every architecture: 12.9 to 19.9\% below those trained on Uniform-cal and SI1000-cal and 8.4 to 10.5\% below those trained on \Name{}-base, with paired 95\% intervals excluding zero in all twelve comparisons. The reduction relative to the calibrated baselines remains 12.0 to 16.2\% after temperature scaling, which removes global over- or under-confidence. Their confidence is also more useful for rejecting uncertain shots: on each decoder's 90\% most confident shots, the LER of \Name{}-trained decoders is 22 to 31\% lower than that of decoders trained on the calibrated baselines, and \Name{}-trained decoders retain the lowest LER at every coverage level we evaluated (80\%, 90\%, 95\%, and all shots).

\begin{figure}[H]
\centering
\includegraphics[width=\linewidth]{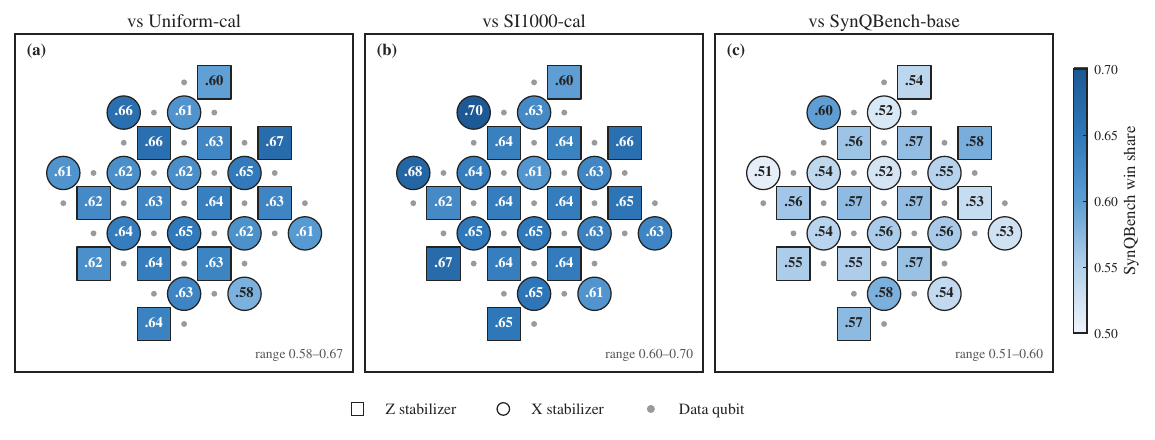}
\caption{Per-stabilizer win share of the \Name{}-trained decoders on the held-out Willow shots, laid out on the distance-5 patch: the fraction of disagreement shots involving each stabilizer that the \Name{}-trained decoder decodes correctly, pooled over the four architectures.}
\label{fig:stabilizer-win-share}
\end{figure}

\paragraph{Per-stabilizer comparison.} Figure~\ref{fig:stabilizer-win-share} localizes the shot-level advantage of Figure~\ref{fig:shot-level} on the device. For each stabilizer, we take the shots on which it reports a detection event in rounds 1--9 and on which the \Name{}-trained decoder and a baseline-trained decoder of the same architecture disagree, pooled over the four architectures, and compute the fraction that the \Name{}-trained decoder decodes correctly. This win share exceeds 0.5 on all 24 stabilizers in all three comparisons, ranging from 0.58 to 0.70 against the calibrated baselines and from 0.51 to 0.60 against \Name{}-base, so the advantage is not confined to a few qubits.

\begin{table}[!htbp]
    \centering
    \fontsize{8}{10}\selectfont
    \caption{Selected-checkpoint LER (\%) of the Transformer decoders. Columns give the training distribution and rows the evaluation set; bold marks the lowest LER in each row. The Willow row uses the 10{,}000 held-out shots, with 95\% Wilson intervals below.}
    \label{tab:downstream-transfer-transformer}
    \setlength{\tabcolsep}{4pt}
    \begin{tabular}{@{}lcccccc@{}}
        \toprule
        & \multicolumn{6}{c}{Training distribution} \\
        \cmidrule(l){2-7}
        Evaluation set & Uniform-base & SI1000-base & Uniform-cal & SI1000-cal & \Name{}-base & \textbf{\Name{}} \\
        \midrule
        Selected epoch & 17 & 26 & 42 & 50 & 29 & 20 \\
        \midrule
        Uniform-base & 0.146 & 0.175 & \textbf{0.108} & 0.134 & 0.128 & 0.129 \\
        SI1000-base & 0.107 & 0.090 & 0.074 & \textbf{0.065} & 0.070 & 0.079 \\
        Uniform-cal & 2.718 & 3.169 & \textbf{2.001} & 2.331 & 2.208 & 2.245 \\
        SI1000-cal & 1.898 & 1.659 & 1.323 & \textbf{1.164} & 1.263 & 1.359 \\
        \Name{}-base & 2.376 & 2.388 & 1.751 & 1.740 & \textbf{1.546} & 1.642 \\
        \Name{} & 3.760 & 4.030 & 2.875 & 2.990 & 2.668 & \textbf{2.366} \\
        \midrule
        Willow (held-out) & 3.82 & 3.90 & 3.26 & 3.25 & 2.83 & \textbf{2.65} \\
        & \scriptsize[3.46, 4.21] & \scriptsize[3.54, 4.30] & \scriptsize[2.93, 3.63] & \scriptsize[2.92, 3.62] & \scriptsize[2.52, 3.17] & \scriptsize[2.35, 2.98] \\
        \bottomrule
    \end{tabular}
\end{table}

\begin{table}[!htbp]
    \centering
    \fontsize{8}{10}\selectfont
    \caption{Selected-checkpoint LER (\%) of the GNN decoders. Columns give the training distribution and rows the evaluation set; bold marks the lowest LER in each row. The Willow row uses the 10{,}000 held-out shots, with 95\% Wilson intervals below.}
    \label{tab:downstream-transfer-gnn}
    \setlength{\tabcolsep}{4pt}
    \begin{tabular}{@{}lcccccc@{}}
        \toprule
        & \multicolumn{6}{c}{Training distribution} \\
        \cmidrule(l){2-7}
        Evaluation set & Uniform-base & SI1000-base & Uniform-cal & SI1000-cal & \Name{}-base & \textbf{\Name{}} \\
        \midrule
        Selected epoch & 33 & 35 & 45 & 39 & 45 & 43 \\
        \midrule
        Uniform-base & 0.165 & 0.211 & \textbf{0.108} & 0.137 & 0.127 & 0.136 \\
        SI1000-base & 0.110 & 0.099 & 0.074 & \textbf{0.064} & 0.070 & 0.082 \\
        Uniform-cal & 3.413 & 3.965 & \textbf{2.101} & 2.473 & 2.388 & 2.423 \\
        SI1000-cal & 2.349 & 2.161 & 1.323 & \textbf{1.166} & 1.284 & 1.386 \\
        \Name{}-base & 3.163 & 3.163 & 1.785 & 1.823 & \textbf{1.647} & 1.742 \\
        \Name{} & 4.481 & 4.732 & 2.957 & 3.142 & 2.840 & \textbf{2.527} \\
        \midrule
        Willow (held-out) & 4.61 & 4.91 & 3.20 & 3.26 & 3.04 & \textbf{2.70} \\
        & \scriptsize[4.22, 5.04] & \scriptsize[4.50, 5.35] & \scriptsize[2.87, 3.56] & \scriptsize[2.93, 3.63] & \scriptsize[2.72, 3.39] & \scriptsize[2.40, 3.04] \\
        \bottomrule
    \end{tabular}
\end{table}

\begin{table}[!htbp]
    \centering
    \fontsize{8}{10}\selectfont
    \caption{Selected-checkpoint LER (\%) of the CNN decoders. Columns give the training distribution and rows the evaluation set; bold marks the lowest LER in each row. The Willow row uses the 10{,}000 held-out shots, with 95\% Wilson intervals below.}
    \label{tab:downstream-transfer-cnn}
    \setlength{\tabcolsep}{4pt}
    \begin{tabular}{@{}lcccccc@{}}
        \toprule
        & \multicolumn{6}{c}{Training distribution} \\
        \cmidrule(l){2-7}
        Evaluation set & Uniform-base & SI1000-base & Uniform-cal & SI1000-cal & \Name{}-base & \textbf{\Name{}} \\
        \midrule
        Selected epoch & 40 & 35 & 101 & 76 & 88 & 115 \\
        \midrule
        Uniform-base & 0.154 & 0.190 & \textbf{0.108} & 0.129 & 0.122 & 0.126 \\
        SI1000-base & 0.108 & 0.089 & 0.073 & \textbf{0.063} & 0.067 & 0.079 \\
        Uniform-cal & 3.095 & 3.458 & \textbf{2.046} & 2.321 & 2.248 & 2.266 \\
        SI1000-cal & 2.022 & 1.718 & 1.310 & \textbf{1.109} & 1.225 & 1.326 \\
        \Name{}-base & 2.664 & 2.599 & 1.739 & 1.714 & \textbf{1.566} & 1.660 \\
        \Name{} & 4.217 & 4.215 & 2.889 & 2.962 & 2.727 & \textbf{2.466} \\
        \midrule
        Willow (held-out) & 4.18 & 4.36 & 3.10 & 3.32 & 2.78 & \textbf{2.71} \\
        & \scriptsize[3.81, 4.59] & \scriptsize[3.98, 4.78] & \scriptsize[2.78, 3.46] & \scriptsize[2.99, 3.69] & \scriptsize[2.48, 3.12] & \scriptsize[2.41, 3.05] \\
        \bottomrule
    \end{tabular}
\end{table}

\begin{table}[!htbp]
    \centering
    \fontsize{8}{10}\selectfont
    \caption{Selected-checkpoint LER (\%) of the MLP decoders. Columns give the training distribution and rows the evaluation set; bold marks the lowest LER in each row. The Willow row uses the 10{,}000 held-out shots, with 95\% Wilson intervals below.}
    \label{tab:downstream-transfer-mlp}
    \setlength{\tabcolsep}{4pt}
    \begin{tabular}{@{}lcccccc@{}}
        \toprule
        & \multicolumn{6}{c}{Training distribution} \\
        \cmidrule(l){2-7}
        Evaluation set & Uniform-base & SI1000-base & Uniform-cal & SI1000-cal & \Name{}-base & \textbf{\Name{}} \\
        \midrule
        Selected epoch & 31 & 19 & 63 & 36 & 42 & 52 \\
        \midrule
        Uniform-base & 0.316 & 0.424 & \textbf{0.163} & 0.226 & 0.185 & 0.203 \\
        SI1000-base & 0.284 & 0.174 & 0.114 & \textbf{0.096} & 0.100 & 0.116 \\
        Uniform-cal & 6.407 & 6.821 & \textbf{3.062} & 3.871 & 3.401 & 3.507 \\
        SI1000-cal & 5.673 & 3.406 & 2.269 & \textbf{1.727} & 1.780 & 2.026 \\
        \Name{}-base & 6.193 & 4.947 & 2.736 & 2.706 & \textbf{2.283} & 2.519 \\
        \Name{} & 7.903 & 7.578 & 4.250 & 4.567 & 3.931 & \textbf{3.564} \\
        \midrule
        Willow (held-out) & 7.41 & 6.63 & 4.27 & 4.23 & 3.73 & \textbf{3.52} \\
        & \scriptsize[6.91, 7.94] & \scriptsize[6.16, 7.13] & \scriptsize[3.89, 4.68] & \scriptsize[3.85, 4.64] & \scriptsize[3.38, 4.12] & \scriptsize[3.18, 3.90] \\
        \bottomrule
    \end{tabular}
\end{table}

\begin{table}[!htbp]
    \centering
    \fontsize{8}{10}\selectfont
    \caption{The fixed MWPM decoder (PyMatching with the Willow RL-optimized prior DEM) on each synthetic test set and on the held-out Willow shots. The gap is the absolute difference from its Willow LER; bold marks the smallest.}
    \label{tab:downstream-fixed-mwpm}
    \begin{tabular}{@{}lrrrr@{}}
        \toprule
        Test set & Shots & Failures & LER (\%) & Gap (pp) \\
        \midrule
        Uniform-base & 1,000,000 & 2,537 & 0.25 & 3.98 \\
        SI1000-base & 1,000,000 & 1,469 & 0.15 & 4.08 \\
        Uniform-cal & 1,000,000 & 34,128 & 3.41 & 0.82 \\
        SI1000-cal & 1,000,000 & 19,684 & 1.97 & 2.26 \\
        \Name{}-base & 1,000,000 & 25,638 & 2.56 & 1.67 \\
        \Name{} & 1,000,000 & 42,728 & 4.27 & \textbf{0.04} \\
        \midrule
        Willow (held-out) & 10,000 & 423 & 4.23 \scriptsize[3.85, 4.64] & -- \\
        \bottomrule
    \end{tabular}
\end{table}

\begin{table}[!htbp]
    \centering
    \fontsize{8}{10}\selectfont
    \caption{Mean absolute sim-to-real LER gap (pp) of each synthetic test benchmark over the 24 neural decoders, with 95\% paired-shot bootstrap intervals, and the gap of the fixed MWPM decoder.}
    \label{tab:gap-intervals}
    \setlength{\tabcolsep}{4pt}
    \begin{tabular}{@{}lcccccc@{}}
        \toprule
        & Uniform-base & SI1000-base & Uniform-cal & SI1000-cal & \Name{}-base & \textbf{\Name{}} \\
        \midrule
        Mean gap (24 decoders) & 3.65 & 3.72 & 0.75 & 1.99 & 1.40 & \textbf{0.23} \\
        & \scriptsize[3.38, 3.93] & \scriptsize[3.45, 4.00] & \scriptsize[0.54, 1.02] & \scriptsize[1.72, 2.27] & \scriptsize[1.13, 1.68] & \scriptsize[0.18, 0.41] \\
        MWPM gap & 3.98 & 4.08 & 0.82 & 2.26 & 1.67 & \textbf{0.04} \\
        \bottomrule
    \end{tabular}
\end{table}

\FloatBarrier

\begin{table}[H]
    \centering
    \fontsize{8}{10}\selectfont
    \caption{Training epochs to reach the best held-out Willow LER of each calibrated baseline: the epoch at which the \Name{}-trained decoder first reaches it, the epoch at which the baseline attains it, and their ratio.}
    \label{tab:epochs-to-reach}
    \begin{tabular}{@{}lcccccc@{}}
        \toprule
        & \multicolumn{3}{c}{vs Uniform-cal} & \multicolumn{3}{c}{vs SI1000-cal} \\
        \cmidrule(lr){2-4} \cmidrule(l){5-7}
        Architecture & \Name{} & Baseline & Ratio & \Name{} & Baseline & Ratio \\
        \midrule
        Transformer & 7 & 30 & 4.3$\times$ & 7 & 54 & 7.7$\times$ \\
        GNN & 16 & 44 & 2.8$\times$ & 16 & 32 & 2.0$\times$ \\
        CNN & 44 & 71 & 1.6$\times$ & 34 & 81 & 2.4$\times$ \\
        MLP & 21 & 70 & 3.3$\times$ & 21 & 30 & 1.4$\times$ \\
        \bottomrule
    \end{tabular}
\end{table}

\makeatletter\setlength{\@fptop}{0pt}\makeatother
\FloatBarrier

\section{Cross-Platform Hardware Profiles}
\label{app:cross-platform-profiles}

\begin{figure}[htbp]
    \centering
    \includegraphics[width=\linewidth]{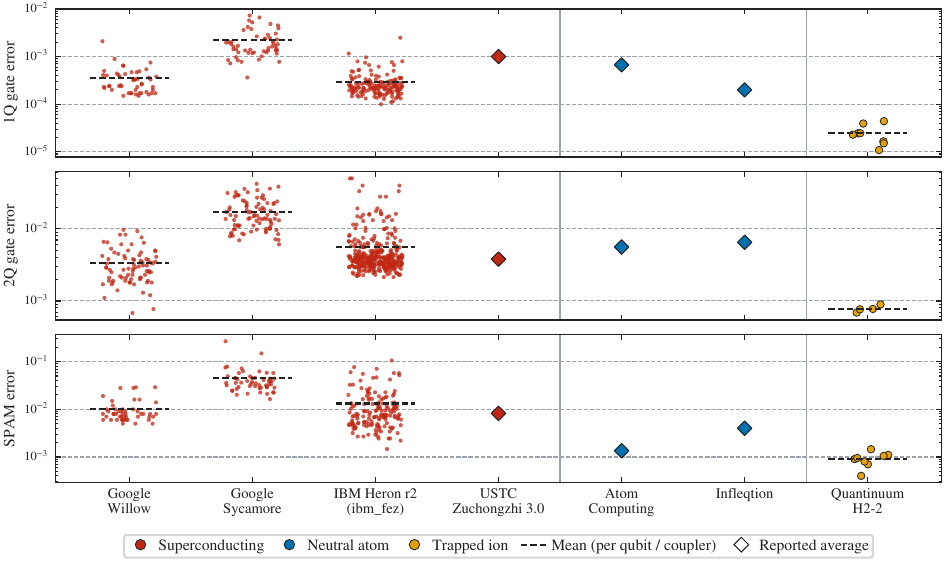}
    \caption{Representative hardware-error profiles across quantum-computing
    platforms. Points show location-resolved values, dashed lines their means,
    and diamonds device-level averages.}
    \label{fig:cross-platform-profiles}
\end{figure}

Figure~\ref{fig:cross-platform-profiles} summarizes representative
single-qubit, two-qubit, and SPAM error profiles for Willow
\citep{GoogleQuantumAI2024Dataset}, Sycamore \citep{cirq}, IBM Heron r2
\citep{qiskitibmruntime}, Zuchongzhi 3.0 \citep{gao2025zuchongzhi}, Atom
Computing \citep{reichardt2024atomcomputing}, Infleqtion
\citep{radnaev2025infleqtion}, and Quantinuum H2-2
\citep{quantinuumhwspecs}. We retain per-qubit and per-coupler values when
available and otherwise use the reported device-level averages.

\end{document}